\documentclass[10pt,journal]{IEEEtran}
\usepackage{amsmath,amssymb,amsfonts}
\usepackage{amsthm}
\usepackage{mathtools}
\usepackage{bm}

\usepackage{array}
\usepackage{booktabs}
\usepackage{graphicx}
\usepackage{microtype}
\usepackage{dsfont}
\usepackage[dvipsnames]{xcolor}
\usepackage{soul}
\usepackage{svg}

\usepackage{subcaption}
\usepackage{algorithm}
\usepackage[noend]{algorithmic}

\usepackage{enumitem}

\setlist[enumerate]{
  topsep=0pt,
  itemsep=-1ex,
  partopsep=1ex,
  parsep=1ex,
  leftmargin=4ex
}

\setlist[itemize]{
  topsep=0pt,
  itemsep=-1ex,
  partopsep=1ex,
  parsep=1ex,
  leftmargin=4ex
}

\usepackage{cite}
\usepackage{url}

\usepackage[
  colorlinks=true,
  urlcolor=blue,
  linkcolor=blue,
  citecolor=blue,
  bookmarks=false
]{hyperref}

\theoremstyle{plain}
\newtheorem{theorem}{Theorem}
\newtheorem{corollary}{Corollary}

\newtheorem{lemma}{Lemma}
\newtheorem{assumption}{Assumption}

\theoremstyle{definition}

\theoremstyle{remark}
\newtheorem{remark}{Remark}

\newcommand{\E}{\mathbb E}

\newcommand{\cN}{\mathcal N}
\newcommand{\cA}{\mathcal A}
\newcommand{\cK}{\mathcal K}
\newcommand{\cS}{\mathcal S}
\newcommand{\cC}{\mathcal C}

\newcommand{\cH}{\mathcal H}

\newcommand{\thb}{\boldsymbol\theta}

\newcommand{\cb}{\mathbf c}
\newcommand{\stateb}{\mathbf s}

\DeclareMathOperator*{\argmin}{arg\,min}

\begin{document}

\title{Online Model Splitting and Layer Migration for Split Federated Learning in Wireless Networks}

\author{Zhuoyi~Zhao, Yanan~Ma, Tao~Li, and Xianhao~Chen%
\thanks{Z. Zhao, T. Li, and X. Chen are with the Department of Electrical and
Computer Engineering, The University of Hong Kong, Hong Kong, China
(e-mail: zhuoyijoeyzhao@connect.hku.hk, lthku999@connect.hku.hk,
xchen@eee.hku.hk).
\textit{(Corresponding author: Xianhao Chen.)}
}%
\thanks{Y. Ma is with the Hong Kong JC STEM Lab of Smart City and
the Department of Computer Science, City University of Hong Kong,
Hong Kong, China (e-mail: yananma8-c@my.cityu.edu.hk).}%
\thanks{The work was supported in part by the Research Grants Council of Hong Kong under Grant 27213824, Grant 17207826, and Grant CRS HKU702/24, and National Natural Science Foundation of China under Grant 62601682.}
}
\maketitle

\maketitle
\begin{abstract}
We study \textit{online model splitting} for split federated learning (SFL) over time-varying wireless networks under long-term client communication-computing budgets. While dynamic cut-layer selection is essential for SFL under time-varying wireless channels, it introduces migration costs of \textit{updated layers} and model inconsistency across heterogeneous copies. In this work, we propose an online SFL framework that allocates client-specific cut-layers at every local training step with layer migration. Specifically, we first establish a unified convergence bound of SFL that captures the cumulative impact of \textit{dynamic, client-specific} cut-layer decisions across clients. Based on this theoretical bound and a layer-migration protocol, we design a Lyapunov drift-plus-penalty controller and a low-complexity grouped greedy solver to jointly optimize learning performance under resource budgets. We show that the proposed controller achieves \textit{sublinear} convergence while satisfying long-term per-client resource constraints. Experiments demonstrate that our method significantly accelerates training and improves final test accuracy compared to baselines.
\end{abstract}
\section{Introduction}
\label{sec:introduction}

Split federated learning (SFL) allows resource-constrained clients to collaboratively co-train a large-scale model with a server while keeping their training data
local~\cite{thapa2022splitfed}. In this paradigm, the deep neural network is partitioned at a \textit{cut-layer}: each client executes the shallow layers up to its selected cut-layer and exchanges activations and gradients with the server, which executes the remaining deep layers. Consequently, cut-layer selection lies at the core of SFL, governing a fundamental accuracy--computing--communication tradeoff: assigning fewer layers to a client reduces its computational workload and improves training accuracy~\cite{lin2025adaptsfl}, but potentially alters the volume of exchanged activations and gradients.


\begin{figure}[t]
    \centering
    \includegraphics[width=0.48\textwidth]{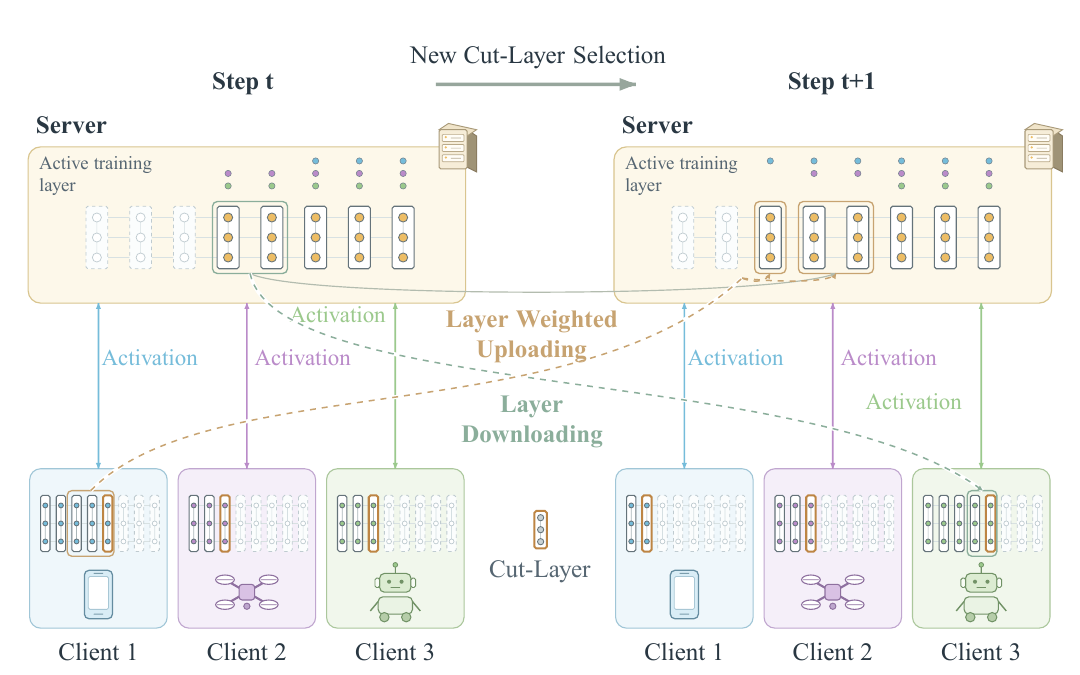}
    \caption{Illustration of client-specific layer migration in split federated learning. A shallower cut-layer selection triggers parameter uploads and data-weighted merging at the server,
whereas a deeper cut-layer triggers downloads of the
corresponding server parameters.}
    \label{fig:layer_migration}
\end{figure}

The optimal cut-layer decision in SFL heavily depends on channel and computing conditions. At the wireless edge, channel coherence times are fairly short, so each client's channel quality can change across training steps. For instance, at a practical carrier frequency of $3.3$~GHz, the TGac stationary-user Doppler model gives a coherence time of approximately $1.2$~s~\cite{perahia2010doppler,3gpp38901}, whereas a global aggregation interval in SFL typically lasts on the order of $10$~s~\cite{hayek2026beyond}, spanning multiple coherence intervals. These dynamics create substantial resource variations across clients and time: enforcing homogeneous cut-layer assignments overlooks client resource heterogeneity, while relying on static cut-layer assignments fails to track resource variations, both severely degrading resource efficiency. Consequently, cut-layer selection in SFL must be \textit{dynamic} and \textit{client-specific} at each \textit{local training step} to adapt to time-varying, heterogeneous resource conditions.

Incorporating online cut-layer selection in SFL introduces three intertwined challenges in layer migration, convergence analysis, and online control that have not been well addressed in prior work.
\textit{First}, when client-specific cut-layers change, the parameters of reassigned layers must be uploaded and merged into existing server-side copies or downloaded to specific clients, as illustrated in Fig.~\ref{fig:layer_migration}. Without carefully designed transfer and merging rules, naively combining client and server copies can bias the model and degrade convergence. 
\textit{Second}, dynamic and client-specific cut-layer selection complicates convergence analysis: a layer may be trained on a client at one step and on the server at another, altering client update contributions and merging copies with different update histories. A unified convergence analysis must therefore account for client-specific cut-layers and trace changing layer placements across subsequent training steps and aggregations. Unfortunately, existing convergence analyses of SFL have not characterized the impact of client-specific, dynamic cut-layer selection. \textit{Third}, layer migration couples cut-layer control across consecutive training steps. Transitioning to a new cut-layer can incur vastly different communication overheads depending on the previous model partitioning,  requiring the controller to balance migration costs, other resource costs, and learning accuracy over time. However, existing adaptive SFL schemes~\cite{xie2026dasfl,yan2023s2fl,wu2022fedadapt,samikwa2024dfl} do not explicitly incorporate layer migration costs into online control. These challenges motivate the research question of this paper: How can we establish a \emph{unified convergence analysis} for SFL under dynamic, client-specific cut-layer selection with layer migration, and design \emph{an online cut-layer controller} subject to time-varying client-specific resource costs?

To answer this question, we develop a unified SFL framework that enables client-specific cut-layer adaptation at every local training step. We establish a generalized convergence analysis for this framework, subsuming existing analyses of SFL with static or uniform cut-layers as special cases. Building on this analysis, we derive a convergence-driven learning surrogate to guide a Lyapunov drift-plus-penalty (DPP) online controller that balances learning accuracy against communication and computation costs under long-term per-client resource budgets. We show that this controller achieves sublinear training convergence and vanishing resource budget violations. Our main contributions are summarized as follows.

\begin{itemize}[leftmargin=0.15in]
\item We design an SFL scheme with layer migration that enables each client to select the cut layer at each training step based on heterogeneous, time-varying resource costs.
\item We derive the first unified convergence bound for SFL under dynamic, client-specific cut-layer selection, yielding a tractable learning surrogate for online control.
\item We formulate a DPP online controller to optimize the learning surrogate under time-varying resource costs. We further develop a low-complexity greedy algorithm to solve the problem efficiently.
\item We show that both the exact DPP and greedy policies achieve an $O(T^{-1/2})$ convergence rate over $T$ steps, with per-client average budget violations vanishing at $O(T^{-1})$.
\end{itemize}

The remainder of this paper is organized as follows. Section~\ref{sec:related_work} reviews the related work, and Section~\ref{sec:model} introduces the dynamic SFL scheme, resource cost model, and problem formulation. Section~\ref{sec:surrogate} establishes the unified convergence bound and derives the learning surrogate. Section~\ref{sec:control} develops the Lyapunov online controller and greedy solver, with theoretical performance guarantees proved in Section~\ref{sec:performance}. Finally, Section~\ref{sec:numerical} presents the numerical results and Section~\ref{sec:conclusion} concludes the paper.


\section{Related Work}
\label{sec:related_work}

\subsection{Convergence Analysis of Split Federated Learning}

Convergence analysis characterizes the performance of learning mechanisms. Han \emph{et al.} analyze SFL
under heterogeneous data and full or partial client participation,
covering strongly convex, convex, and nonconvex objectives~\cite{han2024convergence}. S$^2$FL provides a convergence analysis under non-IID data and
periodic aggregation \cite{yan2023s2fl}. SplitGP analyzes the impact of personalized model aggregation
on training convergence under a fixed model
partition~\cite{han2024splitgp}. AdaptSFL quantifies the effects of model splitting and the client-side aggregation interval on training convergence~\cite{lin2025adaptsfl}. HASFL further incorporates heterogeneous mini-batch sizes into its convergence bound~\cite{lin2026hasfl}. Recent studies establish convergence guarantees for SFL with prescribed client--server model partitions, considering gradient-feedback estimation, unequal client--server update frequencies, momentum fusion, and hybrid first- and zeroth-order optimization
\cite{nair2025fslsage,liang2025musplitfed,chen2026hosfl}. Several studies explore convergence analysis for \emph{dynamic model splitting}. DA-SFL incorporates data deviation and aggregation weights
into its learning analysis \cite{xie2026dasfl}. ASFL derives a bound on the average squared gradient norm involving model discrepancies
and packet errors under an adaptive common cut-layer~\cite{meng2026asfl}. 

However, none of these convergence analyses simultaneously characterize the impacts of 1) heterogeneous cut-layer selection across clients and 2) dynamic cut-layer reconfiguration across training steps. Consequently, existing theoretical bounds cannot be directly utilized to guide online model splitting for resource-heterogeneous SFL clients. The convergence analysis in this paper subsumes prior analyses as special cases.

\subsection{Resource Management for Split Federated Learning}

Beyond theoretical analysis, extensive efforts have been devoted to resource management for SFL in edge networks to mitigate its intensive communication and computing costs~\cite{naseh2026survey}.
ESFL jointly optimizes client-specific cut-layer selection and
server-side computing resource allocation to reduce training
latency~\cite{zhu2024esfl}.
Wei \emph{et al.} jointly optimize cut-layer selection, GPU frequencies,
and transmission powers to balance training latency and energy
consumption~\cite{wei2026efficient}.
By revealing the impact of model splitting on the convergence bound, AdaptSFL coordinates cut-layer selection with the
client-side aggregation interval \cite{lin2025adaptsfl}. Subsequent work, such as HASFL, jointly adapts cut-layers and client mini-batch sizes
\cite{lin2026hasfl}. Guo \emph{et al.} jointly optimize learning mode selection, client-specific cut-layers, mini-batch sizes,
and bandwidth allocation to reduce training latency
in a hybrid learning framework~\cite{guo2026accelerating}. Together, these designs balance the computing and
communication costs across heterogeneous devices.
Resource management methods have also been developed for SFL
systems with multiple edge servers and hierarchical aggregation.
HSFL jointly optimizes wireless and edge computing resources,
device--edge association, and relative local accuracy in a
hierarchical aggregation architecture \cite{khan2024joint}.
Fan \emph{et al.} jointly optimize client-specific cut-layers,
aggregation frequencies, computing resources, and device
transmit powers in a cloud--edge--device SFL architecture
\cite{fan2025madrl}.



\subsection{Online cut-layer Control}

While the aforementioned resource management schemes primarily target static or slowly varying network conditions, another line of work investigates online cut-layer control to adapt to time-varying resource dynamics during training. FedAdapt
combines device clustering with reinforcement learning to adapt
layer-offloading decisions across federated rounds
\cite{wu2022fedadapt}. ARES updates device-specific cut-layers
using measured computation times and estimated network throughput
to balance training time and energy consumption
\cite{samikwa2022ares}. Lee \emph{et al.} use Lyapunov optimization
for dynamic cut-layer selection to minimize energy consumption under
latency and privacy requirements \cite{lee2025lyapunov}. Further studies integrate cut-layer
selection with advanced heuristic training mechanisms. S$^2$FL, DFL, and DASFL further support
client-specific cut-layer selection with heterogeneous resource profiles while coordinating heterogeneous training
through label-aware feature grouping, client model upload
and redistribution, and masked aggregation, respectively
\cite{yan2023s2fl,samikwa2024dfl,li2026dasfl}. Beyond resource-oriented or heuristic cut-layer decisions, \emph{convergence-informed online control} constructs control objectives based on theoretical convergence analysis~\cite{zhao2026admission}. DA-SFL uses
virtual energy queues to guide client scheduling, cut-layer selection,
bandwidth allocation, and aggregation weighting \cite{xie2026dasfl}.
ASFL~\cite{meng2026asfl} jointly controls uniform model splitting and wireless resources while accounting for parameter transfers between consecutive cut-layers; however, it does not consider periodic client-side aggregation, targeting a different problem setting from ours.

In a nutshell, the convergence-informed SFL approaches neither support online control of client-specific cut-layers nor consider the resulting layer migration at each training step. Regarding theoretical guarantees in these online control methods, only ASFL provides explicit objective-gap and constraint-violation bounds under uniform model splitting. Nevertheless, the objective-gap bound therein relies on an assumed additive drift-plus-penalty comparison error, while its upper bound on average constraint violation does not vanish with the training horizon for fixed control parameters.

\section{System Model}
\label{sec:model}

\subsection{Dynamic SFL Training Procedure}

We consider a split federated learning (SFL) system in which clients
$\mathcal N=\{1,\ldots,N\}$ communicate with a server over wireless
links, as shown in Fig.~\ref{fig:layer_migration}. 
The clients and server jointly train a sequential model with $L$
layers and parameters
$\boldsymbol\theta=(\theta_1,\ldots,\theta_L)$.
Client $i$ holds a nonempty local dataset $\mathcal D_i$, with 
$p_i=|\mathcal D_i|/\sum_{k\in\mathcal N}|\mathcal D_k|$
being client $i$'s data weight. Training proceeds over steps $t\in\{0,\ldots,T-1\}$, where aggregation takes place at the end of every $I$ steps,
and $T$ is a multiple of $I$.
At each step $t$, the model is partitioned at a client-specific cut-layer $c_{i,t}\in\mathcal K:=\{1,\ldots,\bar L\}$ ($1\le\bar L\le L$), whereby client $i$ executes the first $c_{i,t}$ layers and the server executes the remaining layers. Collecting these decisions across all clients yields the cut-layer vector $\mathbf c_t=(c_{1,t},\ldots,c_{N,t})\in\mathcal A:=\mathcal K^N$.

\vspace{0.5ex}\noindent\textbf{Layer Migration.} The cut-layer vector $\mathbf c_t$ may differ across clients and change between steps. Before training at each step $t$, the \textit{updated} layers should be transferred to the execution sites specified by $\mathbf c_t$, a process we refer to as \emph{layer migration}. At the start of each aggregation interval ($t\bmod I=0$, including step $0$), each client downloads its selected client-side layers from the global model at the server. In subsequent steps of the interval, client $i$ uploads layers $c_{i,t}+1$ through $c_{i,t-1}$ if $c_{i,t}<c_{i,t-1}$, downloads layers $c_{i,t-1}+1$ through $c_{i,t}$ if $c_{i,t}>c_{i,t-1}$, and retains its unchanged local layers.

For each layer $\ell$, the server forms its shared copy as the data-weighted average of the pre-migration parameters from all clients offloading layer $\ell$, combining newly uploaded local layers with the existing server layer. All transfers and merges use the same pre-migration snapshot, so a downloading client receives the server layer before merging. Formally, the post-migration parameters before training are given by
\begin{equation}
\label{eq:migration}
\begin{aligned}
 \theta^s_{\ell,t}
 &=\frac{\sum_{i\in\mathcal S_{\ell,t}}
                  p_i\theta^-_{i,\ell,t}}
              {P_{\ell,t}},
 \qquad P_{\ell,t}>0,\\
 \theta_{i,\ell,t}
 &=\begin{cases}
     \theta^-_{i,\ell,t}, & i\in\mathcal C_{\ell,t},\\
     \theta^s_{\ell,t}, & i\in\mathcal S_{\ell,t},
   \end{cases}
\end{aligned}
\end{equation}
where $\theta^-_{i,\ell,t}$ and $\theta_{i,\ell,t}$ denote the layer-$\ell$ parameters associated with client $i$ immediately before and after migration, respectively (with client-indexed server parameters referring to the single physical copy $\theta^s_{\ell,t}$). Under $\mathbf c_t$, $\mathcal S_{\ell,t}=\{i\in\mathcal N:c_{i,t}<\ell\}$ and $\mathcal C_{\ell,t}=\mathcal N\setminus\mathcal S_{\ell,t}$ denote the subsets of clients executing layer $\ell$ at the server and locally, respectively, and $P_{\ell,t}=\sum_{i\in\mathcal S_{\ell,t}}p_i$ is the total data weight of the server group (with no active shared copy when $P_{\ell,t}=0$). Notably, the weighted merge in~\eqref{eq:migration} preserves the data-weighted mean of the model copies.

\vspace{0.5ex}\noindent\textbf{Split Training.}
After migration, client $i$ and the server co-train the model
$\boldsymbol\theta_{i,t}=(\theta_{i,1,t},\ldots,\theta_{i,L,t})$, comprising layers $1$ through $c_{i,t}$, and its server-side submodel 
$\theta_{i,\ell,t}=\theta^s_{\ell,t}$ for $\ell>c_{i,t}$.
The global learning objective is the data-weighted empirical loss
\begin{equation}
\label{eq:learning_objective}
 F(\boldsymbol\theta)=\sum_{i\in\mathcal N}p_i F_i(\boldsymbol\theta),
\end{equation}
where $F_i(\boldsymbol\theta)
 =\mathbb E_{\xi\sim\mathcal D_i}[f_i(\boldsymbol\theta;\xi)]$ is the local learning objective, and $f_i$ is the sample loss. 

Each client $i$ samples a fixed-size mini-batch $\xi_{i,t} = (\mathbf{x}_{i,t}, \mathbf{y}_{i,t})$ of inputs and labels, with its loss and gradients evaluated at the post-migration parameters $\boldsymbol\theta_{i,t}$ before any parameter update.
Client $i$ performs forward propagation (FP) through its local submodel
to obtain the cut-layer activations
\begin{equation}
\label{eq:client_forward}
 \mathbf z_{i,t}
 =\varphi_{1:c_{i,t}}
   (\mathbf x_{i,t};\boldsymbol\theta_{i,t}),
\end{equation}
where $\varphi_{a:b}(\cdot;\boldsymbol\theta)$ denotes the forward map through layers $a,\ldots,b$, reducing to the identity map when the range is empty.

If $c_{i,t} < L$, client $i$ uploads
$(\mathbf z_{i,t},\mathbf y_{i,t})$ to the server, which completes
FP, evaluates the mean mini-batch loss, and performs backward
propagation (BP) through
the server-side submodel. The server then returns the gradient
with respect to the cut-layer activations, enabling the client
to complete local BP. When $c_{i,t}=L$,
the client performs the entire training step locally, without
activation or activation-gradient exchanges.

Once all client gradients have been computed, the server aggregates
the parameter gradients for each shared layer over its sharing group:
\begin{equation}
\label{eq:gradients}
 g^s_{\ell,t}
 =
 \frac{\sum_{i\in\mathcal S_{\ell,t}}p_i g_{i,\ell,t}}
      {P_{\ell,t}},
 \qquad P_{\ell,t}>0.
\end{equation}
where $g_{i,\ell,t}=\nabla_\ell f_i(\boldsymbol\theta_{i,t};\xi_{i,t})$
is the layer-$\ell$ parameter gradient of client $i$'s mean mini-batch
loss $f_i(\boldsymbol\theta_{i,t};\xi_{i,t})$.
With a stepsize $\eta>0$, the post-training parameters $\widetilde{\theta}_{i,\ell,t}$ are updated as
\begin{equation}
\label{eq:training_update}
 \widetilde\theta_{i,\ell,t}
 =
 \begin{cases}
   \theta_{i,\ell,t}-\eta g_{i,\ell,t},
      & i\in\mathcal C_{\ell,t},\\
   \theta^s_{\ell,t}-\eta g^s_{\ell,t},
      & i\in\mathcal S_{\ell,t},
 \end{cases}
\end{equation}
while each shared server layer is
updated once and used by all clients in $\mathcal S_{\ell,t}$.

\vspace{0.5ex}\noindent\textbf{Periodic Aggregation.}
At the end of step $t$ with $(t+1)\bmod I=0$, clients upload their
updated local layers. For each layer, the server aggregates the
local copies with weights $p_i$ and its existing shared copy with
weight $P_{\ell,t}$, when that copy is active. Otherwise, in non-aggregation
steps, updated parameters are retained at their current execution sites. The parameters entering the next step are therefore
\begin{equation}
\label{eq:aggregation}
 \theta^-_{i,\ell,t+1}
 =\begin{cases}
    \displaystyle\sum_{k\in\mathcal N}p_k\widetilde\theta_{k,\ell,t},
       & (t+1)\bmod I=0,\\
    \widetilde\theta_{i,\ell,t}, & \text{otherwise}.
  \end{cases}
\end{equation}
After aggregation, each client downloads the
submodel specified by its new cut at the beginning of the next step.

\begin{algorithm}[t]
\caption{Training Protocol for Given Cut-Layers}
\label{alg:protocol}
\begin{algorithmic}[1]
\REQUIRE Initial model at the server, cuts $\{\mathbf c_t\}_{t=0}^{T-1}$,
aggregation interval $I$, and stepsize $\eta$.
\FOR{$t=0,\ldots,T-1$}
  \STATE Migrate layers from a fixed pre-migration
  snapshot using~\eqref{eq:migration}.
  \FORALL{$i\in\cN$}
    \STATE Sample $\xi_{i,t}$; run FP/BP,
    with server assistance only if $c_{i,t}<L$.
  \ENDFOR
  \STATE After all gradients are ready, combine shared gradients
  and update each layer once
  using~\eqref{eq:gradients}--\eqref{eq:training_update}.
  \STATE \textbf{if} $(t+1)\bmod I=0$: upload submodels,
  aggregate by~\eqref{eq:aggregation}, and retain only the server model.
  \STATE \textbf{else}: retain updated copies at their current sites.
\ENDFOR
\end{algorithmic}
\end{algorithm}

\subsection{Resource Cost Model}
Each client's resource budget covers communication and local computing costs. Assuming the server has sufficient computing power and energy budget, we consider only client-side resource budgets in our optimization.

\textbf{Communication Cost.} In SFL, split training exchanges activations and their gradients, whereas layer migration and periodic aggregation transfer layer parameters\footnote{We neglect the cost of uploading labels for server-side loss evaluation, as they can be uploaded once and are often negligible in size compared to activations and activation gradients.}. Let $q_m$ be the size of parameter block $m$, and define the cumulative model size up to layer $k$ as
\begin{equation}
    M_k = \sum_{m=1}^{k} q_m, \qquad M_0 = 0.
    \label{eq:cumulative_model_size}
\end{equation}

Moreover, let $j_t = t \bmod I$ and $\alpha_t = \mathds{1}\{(t+1) \bmod I = 0\}$ indicate aggregation at the end of step $t$. For a candidate cut-layer $k \in \mathcal{K}$, the total uploaded and downloaded bits are
\begin{subequations}\label{eq:directional_volumes}
\begin{align}
    B_{i,t}^{\mathrm{up}}(k) &= A_k^{\mathrm{up}} + \alpha_t M_k +
    \begin{cases}
        0, & j_t = 0, \\
        [M_{c_{i,t-1}} - M_k]^+, & j_t > 0,
    \end{cases} \label{eq:up_bits} \\
    B_{i,t}^{\mathrm{down}}(k) &= A_k^{\mathrm{down}} +
    \begin{cases}
        M_k, & j_t = 0, \\
        [M_k - M_{c_{i,t-1}}]^+, & j_t > 0,
    \end{cases} \label{eq:down_bits}
\end{align}
\end{subequations}
where $A_k^{\mathrm{up}}$ and $A_k^{\mathrm{down}}$ denote the sizes in bits of the uploaded activations and downloaded activation gradients for one mini-batch (with $A_L^{\mathrm{up}} = A_L^{\mathrm{down}} = 0$ for fully local execution), $[x]^+ = \max\{x, 0\}$, and the preceding cut $c_{i,t-1}$ is used only when $j_t > 0$. In~\eqref{eq:directional_volumes}, $\alpha_t M_k$ accounts for uploading the trained client-side layers at the end of an aggregation step, while the piecewise terms capture the layer migration volume at the beginning of the step: when $j_t = 0$ (including step $0$), the client downloads its entire selected client-side submodel, whereas for $j_t > 0$, only the reassigned layers are uploaded or downloaded.

We denote by $\lambda_{i,t}^{\mathrm{up}} \ge 0$ and $\lambda_{i,t}^{\mathrm{down}} \ge 0$ the uplink and downlink resource costs per bit (e.g., energy or channel usage) attributed to client $i$ in step $t$, respectively. These per-bit costs may vary across clients and steps in time-varying wireless networks, but remain fixed within each step. The resulting communication cost is
\begin{equation}
    C_{i,t}^{\mathrm{comm}} = \lambda_{i,t}^{\mathrm{up}} B_{i,t}^{\mathrm{up}}(c_{i,t}) + \lambda_{i,t}^{\mathrm{down}} B_{i,t}^{\mathrm{down}}(c_{i,t}).
    \label{eq:comm_cost}
\end{equation}

\vspace{0.5ex}\noindent\textbf{Client Computation Cost.}
For each layer $\ell$, we denote by $\omega_\ell\ge0$ 
the training workload in one step, including
FP, BP, and the parameter update. The cumulative workload for the client-side submodel
up to layer $\ell$ is then
\begin{equation}
 H_\ell=\sum_{m=1}^{\ell}\omega_m.
 \label{eq:computation_profile}
\end{equation}
with $H_0 = 0$. Given client $i$'s unit workload cost $\mu_i > 0$, which reflects its hardware characteristics, its computation cost in step $t$ is $\mu_i H_{c_{i,t}}$.

\vspace{0.5ex}\noindent\textbf{Total Resource Cost.}
Combining communication and computation, client $i$'s resource cost
in step $t$ is
\begin{equation}
 C_{i,t}
 =C_{i,t}^{\mathrm{comm}}
   +\tau\mu_iH_{c_{i,t}},
 \label{eq:resource_cost}
\end{equation}
where $\tau>0$ balances the relative weight of computing costs against communication costs.

\subsection{Problem Formulation}

We seek a causal cut-selection rule that improves learning subject
to an average resource budget $\Gamma_i$ for each client $i$.
For the nonconvex objective~\eqref{eq:learning_objective}, we measure
learning progress by the time-averaged expected squared gradient norm.  The resulting optimization problem is formulated as
\begin{equation}
\label{eq:model_problem}
\begin{aligned}
 \min_{\mathbf c_0,\ldots,\mathbf c_{T-1}}\quad&
 \frac1T\sum_{t=0}^{T-1}
 \mathbb E\left\|\nabla F\!\left(\sum_i p_i\boldsymbol\theta_{i,t}\right)\right\|^2\\
 \text{subject to}\quad&
 \frac1T\sum_{t=0}^{T-1}C_{i,t}\le\Gamma_i,
 \qquad i\in\mathcal N,\\
 &\mathbf c_t\in\mathcal A,\qquad t\in\{0,\ldots,T-1\}.
\end{aligned}
\end{equation}
The available information for causal cut-layer selection is specified in
Section~\ref{sec:control}. Once the cut-layer is determined, model migration follows the protocol above. 

Directly solving this problem is intractable for three reasons: 1) the learning objective admits no closed-form expression in $\{\mathbf{c}_t\}_{t=0}^{T-1}$ due to stochastic training dynamics; 2) the cut-layer decisions are tightly coupled across time via layer migration, evolving model states, and long-term resource budgets; and 3) even within a single step, the joint decision space $\mathcal{A}=\mathcal{K}^N$ grows exponentially with $N$, with clients coupled through shared server-side layers. To address these challenges, we first derive a convergence upper bound that isolates the impact of cut-layer decisions in Section~\ref{sec:surrogate}, and we then leverage this tractable surrogate to design a low-complexity online control algorithm in Section~\ref{sec:control}.
\section{Convergence Analysis under Model Migration}
\label{sec:surrogate}

We derive a convergence upper bound that explicitly isolates the effect of the
cut decisions in~\eqref{eq:model_problem}. We first
identify a virtual global model preserved by migration, then define an effective
age to bound each layer copy's disagreement from this virtual model. The
resulting cumulative disagreement term supplies the surrogate objective
for the online controller in Section~\ref{sec:control}.

\subsection{Effects of Layer Migration}
To separate the effects of layer migration and training, we define the virtual global model $\overline{\boldsymbol{\theta}}_t = (\overline{\theta}_{1,t}, \dots, \overline{\theta}_{L,t})$ as the data-weighted average across all clients for each layer:
\[
 \bar\theta_{\ell,t}=\sum_i p_i\theta_{i,\ell,t},\quad
 \forall \ell \in \{1, \dots, L\}.
\]
The virtual model is an analytical reference and does not need to be assembled
between aggregations. The weighted merge in~\eqref{eq:migration}
leaves each layer's center unchanged. Together with the training and
aggregation rules, this gives the following identities.

\begin{lemma}[Migration-invariant center and virtual dynamics]
\label{lem:virtual_center}
For any admissible cut sequence, the model copies generated by
Algorithm~\ref{alg:protocol} satisfy
\begin{equation}
 \begin{aligned}
 \bar\theta_{\ell,t}
 &=\sum_i p_i\theta^-_{i,\ell,t},\\
 \bar\theta_{\ell,t+1}
 &=\bar\theta_{\ell,t}-\eta\sum_i p_i g_{i,\ell,t}.
 \end{aligned}
 \label{eq:virtual}
\end{equation}
\end{lemma}
\begin{proof}
The proof can be found in Appendix~\ref{app:virtual}.\end{proof}
Lemma~\ref{lem:virtual_center} shows that layer migration preserves the weighted center, whereas training updates it using the weighted average of client gradients. This update also holds across aggregation steps. However, since each gradient $g_{i,\ell,t}$ is evaluated at client~$i$'s model $\thb_{i,t}$ rather than the virtual model $\bar{\thb}_t$, the convergence analysis must bound the discrepancy between these models and the virtual model.

\subsection{Effective Age of Disagreement}
Between global aggregations, partial gradient sharing causes layer copies to diverge from the virtual global model. To bound this divergence, we associate each active layer copy with a
nonnegative \emph{effective age of disagreement} (or simply \emph{age}), measuring how many effective unshared steps have elapsed since the last global aggregation. 
Let $a^-_{i,\ell,t}$ and $a_{i,\ell,t}$ denote its values immediately
before and after migration, respectively, following the timing
convention of Section~\ref{sec:model}. 


All ages start at zero. Incorporating the end-of-step aggregation indicator $\alpha_t$, the age update during training is
\begin{equation}
 \begin{aligned}
 \delta_{i,\ell,t}&=
 \begin{cases}
 1-p_i,&i\in\cC_{\ell,t},\\
 1-P_{\ell,t},&i\in\cS_{\ell,t},
 \end{cases}\\
 a^-_{i,\ell,t+1}
 &=(1-\alpha_t)(a_{i,\ell,t}+\delta_{i,\ell,t}),
 \end{aligned}
 \label{eq:radius_update}
\end{equation}
where the age increment $\delta_{i,\ell,t}$ represents the data weight outside the copy's gradient-sharing group. In~\eqref{eq:radius_update}, a local copy ($i \in \cC_{\ell,t}$) relies solely on client $i$'s gradient and thus misses the remaining weight $1-p_i$, whereas a server-side shared copy ($i \in \cS_{\ell,t}$) misses only $1-P_{\ell,t}$. In particular, a fully shared layer ($P_{\ell,t}=1$) incurs zero increment, though it can still retain age inherited via the migration rule in~\eqref{eq:radius_migration}. When $\alpha_t=1$, global aggregation resets every age to zero.

During the migration step of Algorithm~\ref{alg:protocol}, local copies retain their pre-migration ages, whereas the server-side shared copy takes the data-weighted root-mean-square (RMS) age of its contributing clients:
\begin{equation}
 a_{i,\ell,t}=
 \begin{cases}
 a^-_{i,\ell,t},&i\in\cC_{\ell,t},\\
 \displaystyle\sqrt{\frac{\sum_{k\in\cS_{\ell,t}}
                  p_k(a^-_{k,\ell,t})^2}{P_{\ell,t}}},
                  &i\in\cS_{\ell,t}.
 \end{cases}
 \label{eq:radius_migration}
\end{equation}
For $P_{\ell,t} > 0$, the second branch defines the server age $a^s_{\ell,t}$. By construction, this RMS rule preserves the data-weighted sum of squared ages for each layer.


\subsection{Convergence Bound}




To derive the convergence bound, we impose the following standard assumptions.

\begin{assumption}[Smoothness and lower boundedness]
\label{ass:smoothness}
Each local objective $F_i$ has a $\beta$-Lipschitz gradient, and
the global objective satisfies
$F^\star=\inf_{\thb}F(\thb)>-\infty$.
\end{assumption}

\begin{assumption}[Stochastic gradient noise]
\label{ass:gradient_noise}
For all $i,\ell,t$, the stochastic gradients satisfy
\begin{align*}
 \E[g_{i,\ell,t}\mid\cH_t]
 &=\nabla_\ell F_i(\thb_{i,t}),\\
 \E\!\left[
   \|g_{i,\ell,t}-\nabla_\ell F_i(\thb_{i,t})\|^2
   \mid\cH_t
 \right]
 &\leq\sigma_\ell^2,
\end{align*}
where $\sigma_\ell\geq0$ is finite, and $\cH_t$ denotes the history immediately before the step-$t$ mini-batches are drawn.\footnote{For analytical convenience, $\cH_t$ is augmented with the fixed resource parameters and the full exogenous uplink/downlink cost trace; this conditioning is used in the analysis and does not grant the controller access to future costs.} The gradient noises of different clients are conditionally
uncorrelated given $\cH_t$.
\end{assumption}

\begin{assumption}[Bounded gradient second moments]
\label{ass:second_moment}
For each layer $\ell$, there exists a finite constant $G_\ell\geq0$
such that
\[
 \E[\|g_{i,\ell,t}\|^2\mid\cH_t]\leq G_\ell^2,
 \qquad \forall\,i,t.
\]
\end{assumption}

We establish the following lemma.

\begin{lemma}[Age-based disagreement bound]
\label{lem:disagreement_bound}
Under Assumption~\ref{ass:second_moment}, for the cut-layer decision and fixed
exogenous environment specified above, the model copies generated by
Algorithm~\ref{alg:protocol} satisfy
\begin{equation}
 \E\|\theta_{i,\ell,t}-\bar\theta_{\ell,t}\|^2
 \leq4\eta^2G_\ell^2a_{i,\ell,t}^2,
 \qquad \forall\,i,\ell,t,
 \label{eq:radius_bound}
\end{equation}
where the ages follow
\eqref{eq:radius_update}--\eqref{eq:radius_migration}.
\end{lemma}
\begin{proof}
The proof can be found in Appendix~\ref{app:radius}.\end{proof}
We aggregate the layerwise age terms using the client weights $p_i$
that appear in Lemma~\ref{lem:virtual_center}.
Combining Lemma~\ref{lem:virtual_center} and Lemma~\ref{lem:disagreement_bound} yields the following convergence result.

\begin{theorem}[Convergence under model migration]
\label{thm:convergence}
Under Assumptions~\ref{ass:smoothness}--\ref{ass:second_moment},
the iterates generated by Algorithm~\ref{alg:protocol}
with a stepsize $0<\eta\leq1/\beta$ satisfy
\begin{equation}
 \frac1T\sum_{t=0}^{T-1}
 \E\|\nabla F(\bar{\thb}_t)\|^2
 \leq \mathsf{Base}_T+\frac{4\beta^2\eta^2}{T}J_T,
 \label{eq:convergence}
\end{equation}
where $J_T=\sum_{t=0}^{T-1}\Phi_t$ is the cumulative disagreement potential with step-$t$ potential $\Phi_t=\sum_{\ell=1}^L G_\ell^2\sum_i p_i a_{i,\ell,t}^2$, and the cut-layer-independent contribution is
\begin{equation}
 \mathsf{Base}_T=
 \frac{2(F(\bar{\thb}_0)-F^\star)}{\eta T}
 +\beta\eta\left(\sum_i p_i^2\right)\sum_{\ell=1}^L\sigma_\ell^2.
 \label{eq:base}
\end{equation}
\end{theorem}
\begin{proof}
The proof can be found in Appendix~\ref{app:convergence}.\end{proof}

Notably, prior convergence bounds either do not explicitly depend on cut-layers~\cite{xie2026dasfl,yan2023s2fl} or depend only on the maximum client-side depth~\cite{lin2025adaptsfl,lin2026hasfl}. By tracking the age of disagreement, Theorem~\ref{thm:convergence} establishes a unified convergence bound for SFL under dynamic, client-specific cut-layers with layer migration.

\textbf{Insights}. The term
$\mathsf{Base}_T$ accounts for the initial objective gap and
stochastic-gradient noise, whereas the impact of the cut-layer decisions $\{c_{i,t}\}$ is captured implicitly through the disagreement ages $a_{i,\ell,t}$ in $J_T$.  We observe that 1) assigning shallower cut-layers (smaller $c_{i,t}$) enlarges the server-side sharing group $\mathcal{S}_{\ell,t}$, which reduces the age increments $\delta_{i,\ell,t}$ and accelerates convergence. 2) Layers with larger gradient sensitivity $G_\ell^2$ penalize the convergence bound more heavily when trained locally without synchronization, and should therefore be prioritized for server-side sharing. 

Since the impact of cut-layer selection is isolated in $J_T$, $J_T$ can serve as a tractable surrogate objective. 
In what follows, we formulate the optimization problem using this surrogate and develop an online cut-layer control policy.

\section{Online Cut-Layer Control}
\label{sec:control}

We now turn the cumulative disagreement surrogate into a causal
cut-selection rule under per-client resource budgets. We first specify
the observations available in each step, then express $J_T$ through
per-step penalties and derive a drift-plus-penalty (DPP) objective.
To reduce the computational complexity of per-step cut-layer selection,
we develop a grouped greedy solver for the DPP objective.

\subsection{Surrogate Optimization and Online Observations}

Given fixed learning parameters, 
the only cut-layer-dependent term in~\eqref{eq:convergence} is proportional
to $J_T$. We therefore retain the resource constraints
in~\eqref{eq:model_problem} and use the surrogate problem to minimize $J_T$:
\begin{equation}
 \begin{aligned}
 \min_{\cb_0,\ldots,\cb_{T-1}}\quad&
       J_T=\sum_{t=0}^{T-1}\Phi_t\\
 \text{subject to}\quad&
       \frac{1}{T}\sum_{t=0}^{T-1}C_{i,t}\leq \Gamma_i,\quad i\in\cN,\\
 &\cb_t\in\cA,\qquad t\in\{0,\ldots,T-1\}.
 \end{aligned}
 \label{eq:surrogate_problem}
\end{equation}
Here $C_{i,t}$ is client $i$'s communication and computation cost
in~\eqref{eq:resource_cost}, and $\Gamma_i\geq0$ is its average budget
per step. 

Before the step-$t$ mini-batches are drawn, the server observes the current state $\stateb_t$, which consists of the phase within an aggregation interval $j_t = t \bmod I$, the current uplink and downlink costs $\{\lambda^{\mathrm{up}}_{i,t}, \lambda^{\mathrm{down}}_{i,t}\}_i$, the incoming disagreement ages, and the preceding cut-layer vector $\cb_{t-1}$ (at $j_t = 0$, the global model resides entirely at the federated server). The costs are exogenous, independent of the candidate cut decisions. In addition, the server also knows the fixed communication and workload profiles, device coefficients $\{\mu_i\}_i$, budgets $\{\Gamma_i\}_i$, data weights $\{p_i\}_i$, gradient bounds $\{G_\ell\}_\ell$, and the communication--computation tradeoff coefficient $\tau$. 




\subsection{Drift-Plus-Penalty Control}
\label{sec:lyapunov_control}

To solve the problem in an online manner, we first express $J_T$ in terms of per-step decisions, then use client-specific queues to enforce the
time-average resource constraints.

\vspace{0.5ex}\noindent\textbf{A Persistence-Weighted Penalty.}
In SFL, a cut-layer decision affects the potential increase produced by the ensuing training update, whose contribution persists until the next
aggregation. For a candidate $\cb$, evaluate $a_{i,\ell,t}$ and
$\delta_{i,\ell,t}$ from the incoming ages using
\eqref{eq:radius_update} and \eqref{eq:radius_migration}.
The resulting potential increase, before a possible aggregation
reset, is
\begin{equation}
 \Psi_t(\stateb_t,\cb)
 =\sum_{\ell=1}^L G_\ell^2\sum_i p_i
  \bigl(2a_{i,\ell,t}\delta_{i,\ell,t} +\delta_{i,\ell,t}^2\bigr).
 \label{eq:potential_increment}
\end{equation}
For the selected cut-layer decision, the age recursion gives
\begin{equation}
 \Phi_{t+1}
 =(1-\alpha_t)\bigl(\Phi_t+\Psi_t(\stateb_t,\cb_t)\bigr).
 \label{eq:potential_recursion}
\end{equation}
This increment appears in $w_t=I-1-j_t$ subsequent pre-update
potentials before aggregation resets the ages. We therefore assign
the per-step penalty
\begin{equation}
\rho_t(\stateb_t,\cb)=w_t\Psi_t(\stateb_t,\cb).
 \label{eq:penalty}
\end{equation}
We can decompose $J_T$ through the following lemma.
\begin{lemma}[Decomposition of $J_T$]
\label{lem:persistence}
Starting from zero ages and summing over complete aggregation intervals,
with $T$ a multiple of $I$, the cumulative disagreement surrogate satisfies
\begin{equation}
 J_T = \sum_{t=0}^{T-1} \rho_t(\stateb_t,\cb_t).
 \label{eq:persistence}
\end{equation}
\end{lemma}
\begin{proof}
The proof can be found in Appendix~\ref{app:persistence}. \end{proof}
The penalty thus
provides an exact per-step decomposition of the cumulative surrogate.

\vspace{0.5ex}\noindent\textbf{Virtual Resource Queues.}
Following the virtual-queue approach to Lyapunov
optimization~\cite{neely2006energy,zhao2026mixed}, we introduce, for each $i\in\cN$,
\begin{equation}
 Q_{i,t+1}=[Q_{i,t}+C_{i,t}-\Gamma_i]^+,\quad Q_{i,0}=0,
 \label{eq:queue}
\end{equation}
where $[x]^+=\max\{x,0\}$. Let
$\mathbf Q_t=(Q_{1,t},\ldots,Q_{N,t})$.
A cost above $\Gamma_i$ increases the queue, while a lower cost
reduces it toward zero. For every client, telescoping the recursion gives
\begin{equation}
 \frac1T\sum_{t=0}^{T-1}C_{i,t}
 \leq\Gamma_i+\frac{Q_{i,T}}{T}.
 \label{eq:queue_budget_relation}
\end{equation}

Thus, client $i$'s time-average budget violation over $T$ steps is bounded by $Q_{i,T}/T$, and the long-term budget constraint holds asymptotically whenever $Q_{i,T} = o(T)$~\cite{neely2012stability}. 
We will show the condition in Section~\ref{sec:performance} 
under which the queues remain bounded so that this excess vanishes as $T$ grows.

\vspace{0.5ex}\noindent\textbf{Lyapunov Function and Per-Step Drift.}
We use the quadratic Lyapunov function
\begin{equation}
 \mathcal L_t=\frac12\sum_i Q_{i,t}^2.
 \label{eq:queue_lyapunov}
\end{equation}
Given the observed state $(\stateb_t,\mathbf Q_t)$ and selected cut
$\cb_t$, the resource costs and next queues are determined. Following the sample-path approach in~\cite{neely2010universal},
we define the one-step Lyapunov drift as
\begin{equation}
 \Delta_t=\mathcal L_{t+1}-\mathcal L_t.
 \label{eq:performance_lyapunov}
\end{equation}
Squaring each queue recursion and summing over clients gives,
for any admissible cut-layer decision,
\begin{equation}
 \Delta_t
 \leq\sum_i Q_{i,t}(C_{i,t}-\Gamma_i)
       +\frac12\sum_i(C_{i,t}-\Gamma_i)^2.
 \label{eq:performance_queue_drift}
\end{equation}
Since the observed costs and action set $\cA$ are finite, there exists a state-dependent, action-independent upper bound $C_{i,\max,t} \geq \Gamma_i$ for each client $i$ such that $0 \leq C_{i,t}(\cb) \leq C_{i,\max,t}$ for all $\cb \in \cA$. Consequently, the second term in~\eqref{eq:performance_queue_drift}
is at most $\frac{1}{2}\sum_i C_{i,\max,t}^2$. These time-varying upper bounds appear only in the drift analysis and need not be computed by the controller.

\vspace{0.5ex}\noindent\textbf{Drift-Plus-Penalty Minimization.}
To balance disagreement against growth of the resource queues,
introduce a control weight $V>0$ and the per-step DPP expression
\begin{equation}
 \Delta_t+V\rho_t(\stateb_t,\cb_t).
 \label{eq:drift_plus_penalty}
\end{equation}
The queue-drift bound implies
\begin{equation}
 \begin{aligned}
 \Delta_t+V\rho_t(\stateb_t,\cb_t)
 &\leq\frac12\sum_i C_{i,\max,t}^2-\sum_i Q_{i,t}\Gamma_i\\
 &\quad+\sum_i Q_{i,t}C_{i,t}(\cb_t)+V\rho_t(\stateb_t,\cb_t).
 \end{aligned}
 \label{eq:performance_dpp_bound}
\end{equation}
The first two terms do not depend on the current action. Consequently, we define
the per-step DPP objective as
\begin{equation}
 \mathcal D_t(\cb)=\sum_i Q_{i,t}C_{i,t}(\cb)+V\rho_t(\stateb_t,\cb),
 \label{eq:dpp_objective}
\end{equation}
where weight $V$ sets the emphasis on the disagreement penalty, while $Q_{i,t}$ dynamically penalizes client $i$'s resource usage.

Minimizing this upper bound yields the exact DPP rule
\begin{equation}
 \cb_t^\star\in\argmin_{\cb\in\cA}\mathcal D_t(\cb).
 \label{eq:dpp}
\end{equation}
where ties can be resolved deterministically. 

\subsection{A Low-complexity Greedy Solver}

The queue-weighted resource term in~\eqref{eq:dpp_objective} is separable across clients,
but the disagreement penalty couples clients sharing a server-side
layer. Reducing this penalty may therefore require jointly updating the cut-layers of multiple clients,  making exhaustive search exponentially more
expensive as the number of clients grows. Thus, we implement greedy search
with grouped updates, following the block-coordinate
principle~\cite{wright2015coordinate}, while retaining a
minimum-resource comparison action for the performance analysis.

We initialize the search with the minimum-resource action, defined
coordinatewise at the observed state by
\begin{equation}
 c_{i,t}^{\mathrm{mr}}\in
 \argmin_{k\in\cK}h_{i,t}(k),\qquad i\in\cN.
 \label{eq:minresource}
\end{equation}
Because $\cA=\cK^N$ and $C_{i,t}(\cb)=h_{i,t}(c_i)$, these
independent minima form one admissible action that minimizes every
client's cost simultaneously. Write
$C_{i,t}^{\mathrm{mr}}=C_{i,t}(\cb_t^{\mathrm{mr}})$ and
$\rho_t^{\mathrm{mr}}=\rho_t(\stateb_t,\cb_t^{\mathrm{mr}})$.
Then $C_{i,t}(\cb)\geq C_{i,t}^{\mathrm{mr}}$ for every $i$ and
$\cb\in\cA$, including when $Q_{i,t}=0$.

In each iteration, the solver traverses layers $\ell=2,\ldots,\bar L$ using a maximum
group size of $b=\lceil\log_2N\rceil$.
At layer $\ell$, clients with current cut-layers within
$\{\ell-1,\ell\}$ are ordered by client index and partitioned into consecutive groups of $b$ clients (with
the last group possibly containing fewer). For each group $B$, the solver holds the remaining cut-layers $\cb_{-B}$ fixed and
evaluates all $2^{|B|}$ joint assignments for the clients
in $B$, where $(\mathbf{u}, \cb_{-B})$ denotes the resulting cut-layer vector. Although each assignment alters only the sharing configuration of layer $\ell$, it is scored under the full DPP objective~\eqref{eq:dpp_objective}, and an update is accepted only if it strictly reduces the objective. Ties in initialization and group minimization are broken deterministically. The search stops after at most
$K_{\mathrm{sw}}\geq 1$ iterations, or earlier if a complete iteration yields no improvement.

\begin{algorithm}[t]
\caption{Online DPP Cut-Layer Control}
\label{alg:controller}
\begin{algorithmic}[1]
\REQUIRE Common initial model, fixed profiles and coefficients,
$V>0$, budgets $\{\Gamma_i\}_i$, and sweep limit $K_{\mathrm{sw}}$.
\STATE Initialize the global model at the server;
set incoming ages and $Q_{i,0}$ to zero for all $i$.
\FOR{$t=0,\ldots,T-1$}
 \STATE Observe $\stateb_t$; keep incoming records fixed during search.
 \STATE Initialize $\cb\leftarrow\cb_t^{\mathrm{mr}}$
 by~\eqref{eq:minresource}.
 \FOR{at most $K_{\mathrm{sw}}$ sweeps}
  \FOR{layers $\ell=2,\ldots,\bar L$ and their
  index-ordered groups $B$}
   \STATE Find $\mathbf u\in\{\ell-1,\ell\}^{|B|}$ minimizing
   $\mathcal D_t(\mathbf u,\cb_{-B})$.
   \STATE Set $\cb_B\leftarrow\mathbf u$ only if
   $\mathcal D_t(\mathbf u,\cb_{-B})<\mathcal D_t(\cb)$.
  \ENDFOR
  \STATE Stop the sweeps if no update was accepted in this sweep.
 \ENDFOR
 \STATE Set $\cb_t\leftarrow\cb$; evaluate $C_{i,t}(\cb_t)$ for all $i$.
 \STATE Execute step $t$ of Algorithm~\ref{alg:protocol} with $\cb_t$.
 \STATE Update ages by \eqref{eq:radius_update}-- \eqref{eq:radius_migration}
 and queues by~\eqref{eq:queue}.
\ENDFOR
\end{algorithmic}
\end{algorithm}

With the cached layer statistics derived in Appendix~\ref{app:complexity}, evaluating
a single client's switch between the two adjacent cut-layers takes constant time. By enumerating a group of size $m$ in
Gray-code order (so that successive assignments differ in one client), the group can be evaluated in $O(m+2^m)$ time, including setup and restoration of the selected
assignment. Since each layer contains at most $\lceil N/b\rceil$ groups, the overall complexity, including initialization, is
$ O(K_{\mathrm{sw}}\bar L N^2/\log_2 N)$.

Note that the property needed for the performance analysis is the comparison
\begin{equation}
 \mathcal D_t(\cb_t)\leq\mathcal D_t(\cb_t^{\mathrm{mr}}).
 \label{eq:reference_dominance}
\end{equation}

Exact DPP satisfies this constraint by minimization. Algorithm~\ref{alg:controller} satisfies it through minimum-resource initialization and strict improvement, even when the search is stopped early.
Since $Q_{i,t}\geq0$, $V>0$, and
$C_{i,t}(\cb_t)\geq C_{i,t}^{\mathrm{mr}}$ for every client, it also gives
$\rho_t(\stateb_t,\cb_t)\leq \rho_t^{\mathrm{mr}}$.
Section~\ref{sec:performance} uses this comparison to establish performance guarantees for both solvers.

\section{Performance Guarantees}
\label{sec:performance}
In this section, we establish theoretical performance guarantees for both the exact DPP rule and the greedy solver in Algorithm~\ref{alg:controller}. Using the minimum-resource comparison from Section~\ref{sec:control}, we first bound the cumulative disagreement and substitute it into Theorem~\ref{thm:convergence} to obtain our main convergence guarantee. Under a uniform resource-slack condition, we then bound each client's virtual queue and time-average budget violation, concluding with the joint convergence and resource trade-off.

\subsection{Disagreement Control and Convergence Guarantees}

At the controller's current state, $\cb_t^{\mathrm{mr}}$ minimizes
every client's cost, so $C_{i,t}-C_{i,t}^{\mathrm{mr}}\geq0$.
Rearranging the DPP comparison~\eqref{eq:reference_dominance},
with $V>0$, gives
\begin{equation}
 \rho_t(\stateb_t,\cb_t)
 \leq \rho_t^{\mathrm{mr}}
 -\frac1V\sum_i Q_{i,t}
       \bigl(C_{i,t}-C_{i,t}^{\mathrm{mr}}\bigr).
 \label{eq:penalty_dominance}
\end{equation}
The comparison holds for
exact DPP and for the greedy solver even when it stops early.

For any integer horizon $T\geq1$, define the cumulative correction
\begin{equation}
 q_T:=\frac1V\sum_{t=0}^{T-1}\sum_i
 Q_{i,t}\bigl(C_{i,t}-C_{i,t}^{\mathrm{mr}}\bigr)\geq0,
 \label{eq:queue_correction}
\end{equation}
which is the cumulative penalty reduction
certified by the queue-weighted spending above the minimum-resource
action. 

To bound the reference penalties, we define the uniform average
penalty envelope over an aggregation interval, for $I\geq2$, as
\begin{align}
 \mathsf A_I:={}&\frac{I-1}{6}\Bigl[(2I-1)G_1^2\zeta+\bigl(2(I-2)\delta_{\max}\chi+3\zeta\bigr)
                 \sum_{\ell=2}^{\bar L}G_\ell^2\Bigr],
 \label{eq:average_disagreement_bound}
\end{align}
where $\chi=\sum_i p_i(1-p_i)$,
$\zeta=\sum_i p_i(1-p_i)^2$, and
$\delta_{\max}=1-\min_i p_i$ depend only on the client weights.
$\mathsf A_I$ is derived in Appendix~\ref{app:performance} by averaging a phase envelope $\overline{\rho}_j$
obtained from the age bounds between aggregation resets.

\begin{theorem}[Cumulative disagreement bound]
\label{thm:guarantee}
Suppose $I\geq2$, $T$ is a multiple of $I$, and the ages start at
the common reset. Under either the exact DPP rule or
Algorithm~\ref{alg:controller} with $V>0$, the cumulative disagreement satisfies
\begin{equation}
 J_T\leq\sum_{t=0}^{T-1}\rho_t^{\mathrm{mr}}-q_T
       \leq T\mathsf A_I-q_T.
 \label{eq:guarantee}
\end{equation}
In particular, $0\leq q_T\leq T\mathsf A_I$.
\end{theorem}

\begin{proof}
The proof is provided in Appendix~\ref{app:performance}.
\end{proof}

For fixed client weights and layer bounds, $\mathsf A_I$ grows at
most quadratically with $I$. This worst-case envelope follows from our learning procedure
and applies to any admissible cut-layer trajectories. 
Substituting the refined bound into~\eqref{eq:convergence} retains
the controller-induced correction in the learning guarantee. We formalize the resulting stationarity bound below.

\begin{corollary}[Convergence guarantee]
\label{cor:transfer}
Under the conditions of Theorems~\ref{thm:convergence}
and~\ref{thm:guarantee} (where $I \geq 2$), either controller (i.e., the exact DPP rule~\eqref{eq:dpp_objective} or greedy solver in Algorithm~\ref{alg:controller}) satisfies
\begin{equation}
 \frac1T\sum_{t=0}^{T-1}
 \E\|\nabla F(\bar{\thb}_t)\|^2
 \leq\mathsf{Base}_T+
 4\beta^2\eta^2\left(\mathsf A_I-\frac{q_T}{T}\right).
 \label{eq:transfer}
\end{equation}
\end{corollary}

When $I=1$, every age resets after each update, so $J_T=0$ and the RHS of the convergence bound reduces to $\mathsf{Base}_T$.
We interpret the convergence rate together with the resource bound
at the end of this section.

\subsection{Per-Client Resource Guarantees}

The convergence guarantee alone does not ensure bounded resource queues. We therefore impose bounded per-step costs and uniform slack for the
minimum-resource action at every reachable state.

\begin{assumption}[Per-client bounded costs and uniform slack]
\label{ass:budget}
For each client $i$, there exist finite constants
$C_{i,\max}\geq\Gamma_i\geq0$ and $\sigma_i>0$, independent of
the horizon, such that the following conditions hold at every step
and every pre-step history reachable from a common reset.
Every candidate cut-layer decision satisfies
\begin{equation}
 0\leq C_{i,t}(\cb)\leq C_{i,\max},
 \qquad \forall\,\cb\in\cA,\ i\in\cN.
 \label{eq:uniform_cost_bound}
\end{equation}
Moreover, the minimum-resource action satisfies the following uniform slack condition:
\begin{equation}
 C_{i,t}^{\mathrm{mr}}=\min_{k\in\cK}h_{i,t}(k)
 \leq\Gamma_i-\sigma_i,\qquad i\in\cN.
 \label{eq:budget_assumption}
\end{equation}
\end{assumption}

Assumption~\ref{ass:budget} imposes a Slater-type condition similar to those used in online resource allocation~\cite{neely2010universal,chen2017proactive}, though enforced uniformly per step and per client rather than in expectation or over a total budget.
Cost separability and the product action set ensure that
one action attains all the client minima simultaneously. The assumption
applies to the combined uplink, downlink, and computation cost in
\eqref{eq:resource_cost}, with one total budget per client.
For example, suppose the directional costs satisfy
$0\leq\lambda^{\mathrm{up}}_{i,t}\leq\bar\lambda_i^{\mathrm{up}}$
and $0\leq\lambda^{\mathrm{down}}_{i,t}\leq\bar\lambda_i^{\mathrm{down}}$.
Define $A_{\max}^{\mathrm{up}}:=\max_{k\in\cK}A_k^{\mathrm{up}}$
and $A_{\max}^{\mathrm{down}}:=\max_{k\in\cK}A_k^{\mathrm{down}}$.
The per-step model-transfer volume in either direction is at most
$M_{\bar L}$ under the protocol, so a valid communication-cost bound is
\[
 C_{i,\max}^{\mathrm{comm}}={}
 \bar\lambda_i^{\mathrm{up}}(A_{\max}^{\mathrm{up}}+M_{\bar L})+\bar\lambda_i^{\mathrm{down}}(A_{\max}^{\mathrm{down}}+M_{\bar L}).
\]
One valid total-cost ceiling is then
\[
 C_{i,\max}=\max\!\left\{\Gamma_i,\,
 C_{i,\max}^{\mathrm{comm}}+\tau\mu_i H_{\bar L}\right\}.
\]
Note that bounded uplink and downlink costs alone only ensure that per-step costs are finite. Uniform slack must hold for the selected budgets and these combined
directional costs.

Taking the maximum of $\overline{\rho}_j$ over $j$ gives the finite penalty ceiling
\begin{equation}
 \rho_{\max}:=\max_{j\in\{0,\ldots,I-1\}}\overline{\rho}_j,
 \qquad 0\leq \rho_t\leq \rho_t^{\mathrm{mr}}\leq \rho_{\max}.
 \label{eq:penalty_ceiling}
\end{equation}
Reference dominance and Assumption~\ref{ass:budget} give
\begin{equation}
 \Delta_t+V\rho_t
 \leq\frac12\sum_i C_{i,\max}^2
       -\sum_i\sigma_iQ_{i,t}+V\rho_{\max}.
 \label{eq:performance_reference_drift}
\end{equation}

Consequently, when the virtual queues become sufficiently large, the Lyapunov drift $\Delta_t$ becomes negative.

Let $d_i:=(C_{i,\max}-\Gamma_i)^+$ bound the single-step increase
of queue $i$, and define its average budget
excess by
\begin{equation}
 \nu_{i,T}:=\left[\frac1T\sum_{t=0}^{T-1}C_{i,t}
                         -\Gamma_i\right]^+.
 \label{eq:average_budget_excess}
\end{equation}
which measures the net budget overrun over the $T$-step horizon. We then have the following theorem.

\begin{theorem}[Per-client resource guarantees]
\label{thm:resource_budgets}
Under Assumption~\ref{ass:budget}, either exact DPP or
Algorithm~\ref{alg:controller}, with $I\geq2$, $V>0$, and
$Q_{i,0}=0$, satisfies, for every client $i$ and all $t\geq0$,
\begin{equation}
 Q_{i,t}\leq d_i+\frac{V\rho_{\max}}{\sigma_i}.
 \label{eq:individual_queue_bound}
\end{equation}
For every integer horizon $T\geq1$, it also satisfies
\begin{equation}
 Q_{i,T}\leq d_i+\sqrt{2Vq_T},
 \qquad \nu_{i,T}\leq\frac{Q_{i,T}}{T}.
 \label{eq:correction_queue_bound}
\end{equation}
\end{theorem}

\begin{proof}

The proof is provided in Appendix~\ref{app:performance}.
\end{proof}

Combining the two theorems yields
\begin{subequations}
\label{eq:joint_learning_resource}
\begin{align}
 \frac{J_T}{T}
 &\leq\mathsf A_I-\frac{q_T}{T},
 \label{eq:joint_disagreement}\\
 \nu_{i,T}
 &\leq\frac{d_i+\min\{\sqrt{2Vq_T},\,V\rho_{\max}/\sigma_i\}}{T}.
 \label{eq:budget_guarantee}
\end{align}
\end{subequations}
The correction term $q_T$ thus refines both guarantees: it reduces
the disagreement bound and limits the budget excess through the
queue-growth bound. Meanwhile, the uniform queue bound caps the latter
regardless of $q_T$. Note that a larger correction does not imply larger actual
budget excess, since queues can subsequently decrease.
\begin{remark}
\label{rem:learning_resource_scaling}
Consider horizons being multiples of $I$. Set $V=vT^a$ and $\eta_T=\gamma/\sqrt T$, with $v,\gamma>0$
and $0\leq a<1$. For sufficiently large $T$, $\eta_T\leq1/\beta$, and the right-hand
side of~\eqref{eq:transfer} satisfies
\begin{align}
 &\mathsf{Base}_T+
 \frac{4\beta^2\gamma^2}{T}
       \left(\mathsf A_I-\frac{q_T}{T}\right)\nonumber\\
 &\qquad\leq\mathsf{Base}_T+
       \frac{4\beta^2\gamma^2\mathsf A_I}{T}
       =O(T^{-1/2})+O(T^{-1}).
 \label{eq:convergence_order}
\end{align}
Meanwhile, $\nu_{i,T}=O(T^{a-1})\to0$. Thus the learning bound
retains order $T^{-1/2}$ while every client's average budget
excess vanishes.

Furthermore, if the realized correction scales as $q_T=\Theta(T^b)$ for some
$0\leq b\leq1$, it subtracts $\Theta(T^{b-2})$ from the learning
upper bound, and~\eqref{eq:budget_guarantee} gives
\begin{equation}
 \nu_{i,T}=O\!\left(T^{\min\{a,(a+b)/2\}-1}\right).
 \label{eq:conditional_budget_order}
\end{equation}
which tightens the worst-case $O(T^{a-1})$ budget-excess rate whenever $b<a$. In particular, $q_T=\Theta(T)$ (i.e., $b=1$) improves the disagreement
contribution at order $T^{-1}$. If $q_T/T\to r>0$, its limiting
coefficient decreases from $\mathsf A_I$ to $\mathsf A_I-r$.
With fixed $V$ ($a=0$), this improvement coexists with
$\nu_{i,T}=O(T^{-1})$. Here, the exponent $a$ in $V = \Theta(T^a)$ is a tunable design parameter, whereas $b$ characterizes the empirical growth rate of the realized reduction $q_T = \Theta(T^b)$ along the system trajectory and cannot be set a priori. While the refined rates in terms of $b$ are conditional on this trajectory scaling, our main worst-case convergence and budget-violation orders hold without such a condition.
\end{remark}

In summary, for fixed $I$ and learning constants, our online controller preserves the canonical $\mathcal{O}(1/\sqrt{T})$ convergence rate of non-convex stochastic optimization, while ensuring that time-averaged budget violation decays to zero as $T$ grows.
\section{Numerical Results}
\label{sec:numerical}
We next compare the learning performance of SFL-DPP with that of the baseline methods.


\begin{figure*}[t]
    \centering
    \begin{subfigure}[t]{0.24\textwidth}
        \centering
        \includegraphics[width=\linewidth]{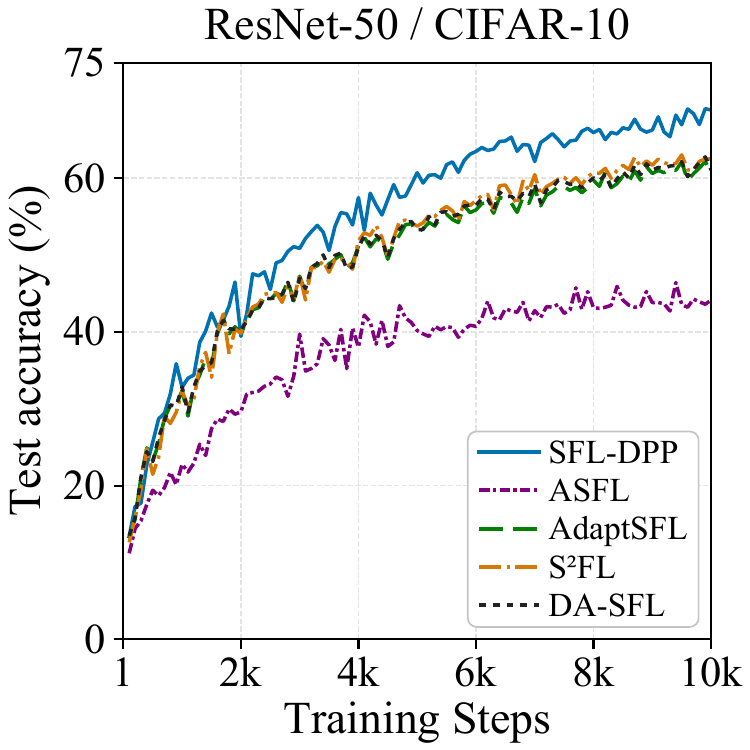}
        \caption{ResNet-50 on CIFAR-10.}
        \label{fig:accuracy_resnet50}
    \end{subfigure}\hfill
    \begin{subfigure}[t]{0.24\textwidth}
        \centering
        \includegraphics[width=\linewidth]{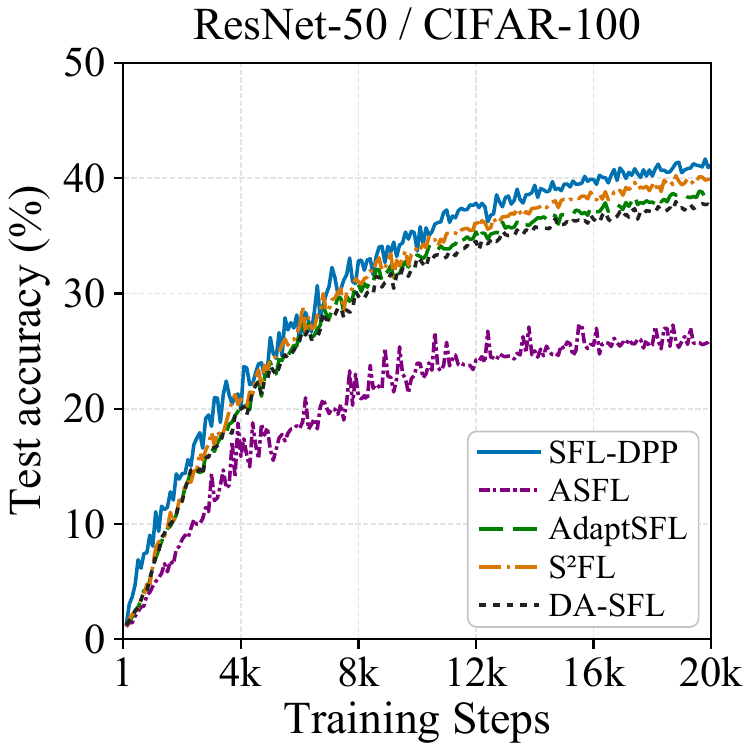}
        \caption{ResNet-50 on CIFAR-100.}
        \label{fig:accuracy_resnet50_cifar100}
    \end{subfigure}\hfill
    \begin{subfigure}[t]{0.24\textwidth}
        \centering
        \includegraphics[width=\linewidth]{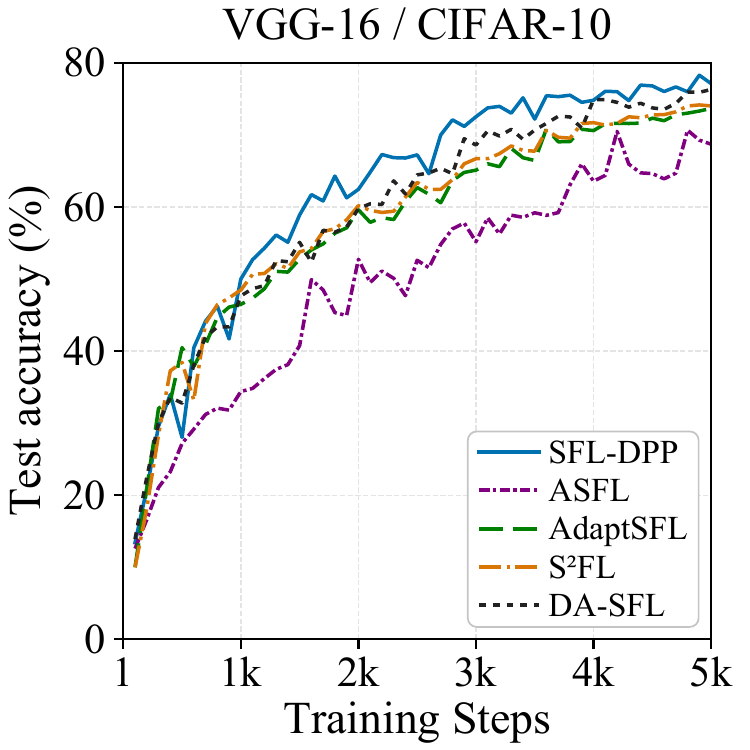}
        \caption{VGG-16 on CIFAR-10.}
        \label{fig:accuracy_vgg16}
    \end{subfigure}\hfill
    \begin{subfigure}[t]{0.24\textwidth}
        \centering
        \includegraphics[width=\linewidth]{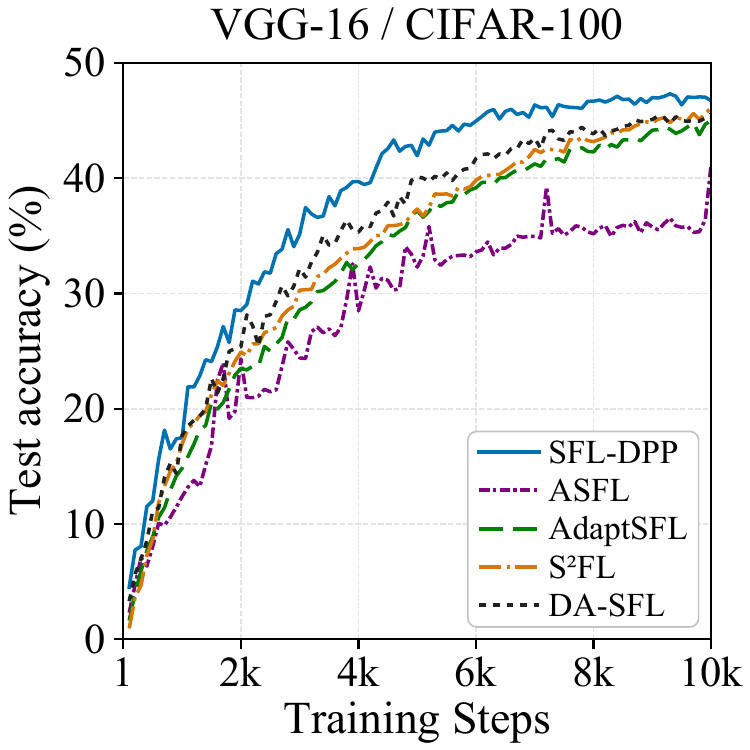}
        \caption{VGG-16 on CIFAR-100.}
        \label{fig:accuracy_vgg16_cifar100}
    \end{subfigure}
    \caption{Test accuracy on CIFAR-10 and CIFAR-100 with non-i.i.d. client data.}
    \label{fig:test_accuracy}
\end{figure*}
\begin{figure*}[t]
    \centering
    \begin{subfigure}[t]{0.24\textwidth}
        \centering
        \includegraphics[width=\linewidth]{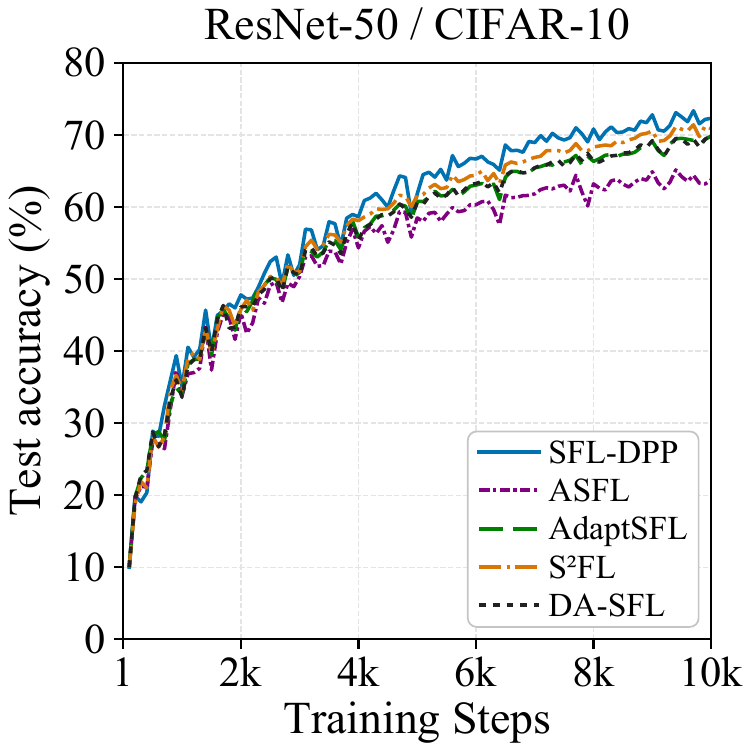}
        \caption{ResNet-50 on CIFAR-10.}
        \label{fig:accuracy_resnet50_iid}
    \end{subfigure}\hfill
    \begin{subfigure}[t]{0.24\textwidth}
        \centering
        \includegraphics[width=\linewidth]{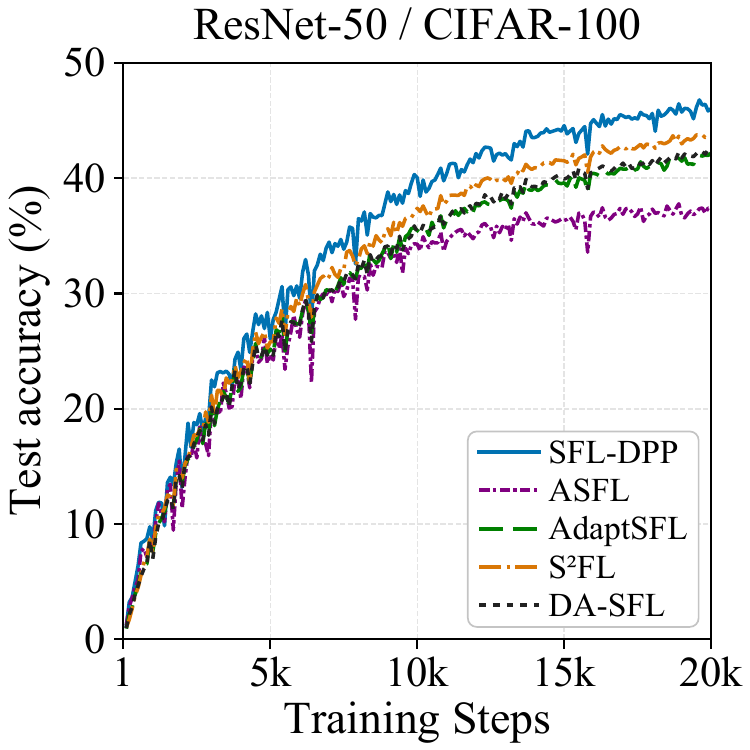}
        \caption{ResNet-50 on CIFAR-100.}
        \label{fig:accuracy_resnet50_cifar100_iid}
    \end{subfigure}\hfill
    \begin{subfigure}[t]{0.24\textwidth}
        \centering
        \includegraphics[width=\linewidth]{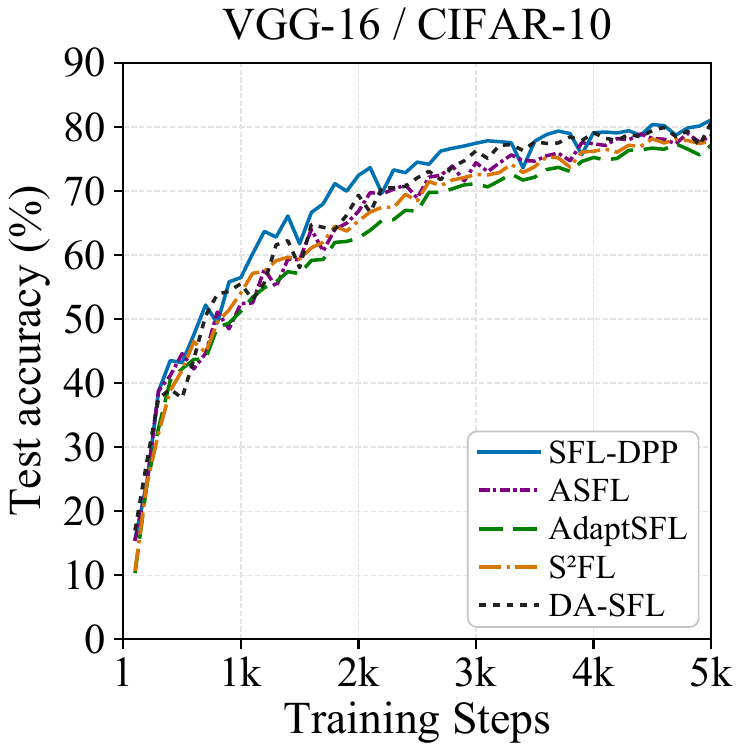}
        \caption{VGG-16 on CIFAR-10.}
        \label{fig:accuracy_vgg16_iid}
    \end{subfigure}\hfill
    \begin{subfigure}[t]{0.24\textwidth}
        \centering
        \includegraphics[width=\linewidth]{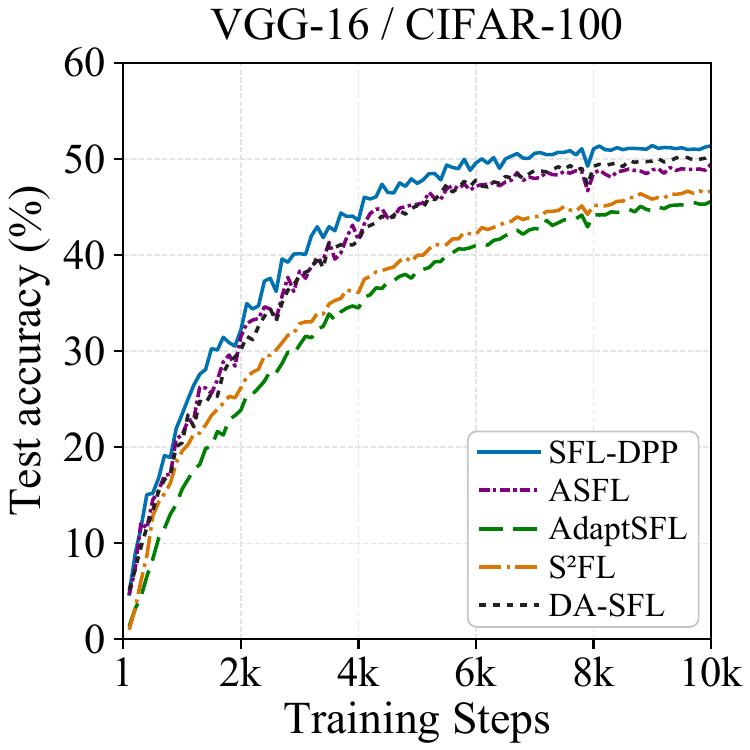}
        \caption{VGG-16 on CIFAR-100.}
        \label{fig:accuracy_vgg16_cifar100_iid}
    \end{subfigure}
    \caption{Test accuracy on CIFAR-10 and CIFAR-100 with i.i.d. client data.}
    \label{fig:test_accuracy_iid}
\end{figure*}
\begin{figure}[t]
    \centering
    \begin{subfigure}[t]{0.48\linewidth}
        \centering
        \includegraphics[width=\linewidth]{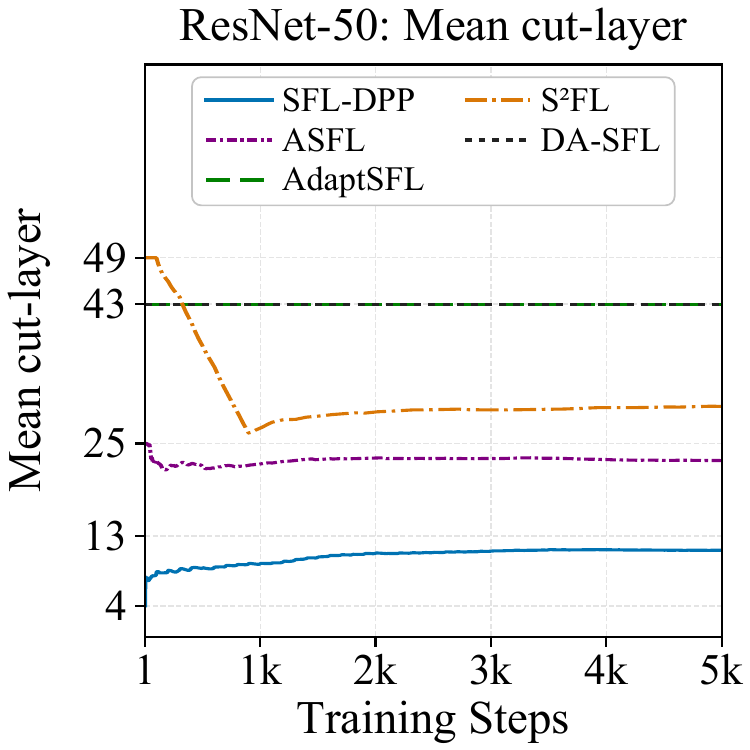}
        \caption{ResNet-50.}
        \label{fig:mean_cut_layer_resnet50}
    \end{subfigure}\hfill
    \begin{subfigure}[t]{0.48\linewidth}
        \centering
        \includegraphics[width=\linewidth]{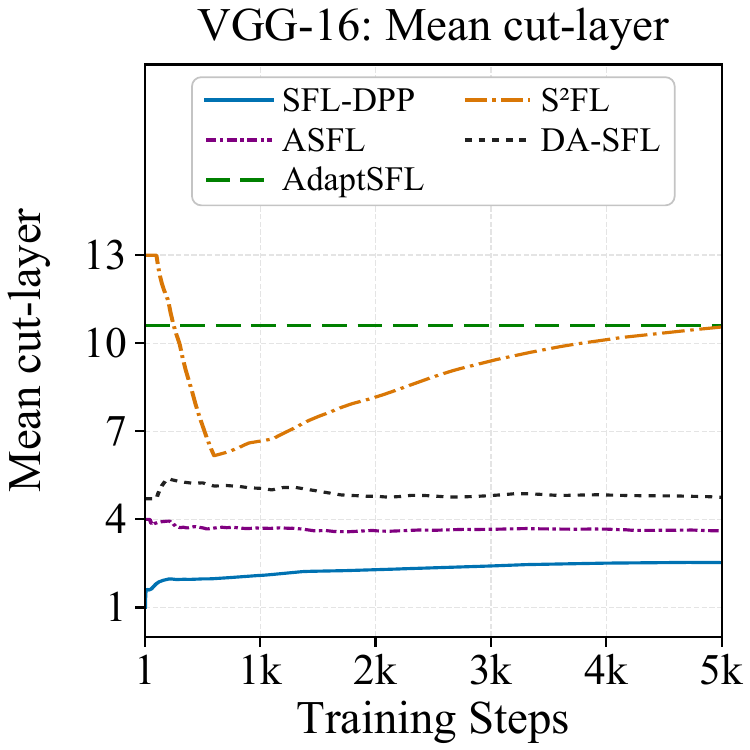}
        \caption{VGG-16.}
        \label{fig:mean_cut_layer_vgg16}
    \end{subfigure}
    \caption{Cumulative mean cut-layer across clients, averaged over five resource realizations.}
    \label{fig:mean_cut_layer}
\end{figure}

\begin{figure}[t]
    \centering
    \begin{subfigure}[t]{0.48\linewidth}
        \centering
        \includegraphics[width=\linewidth]{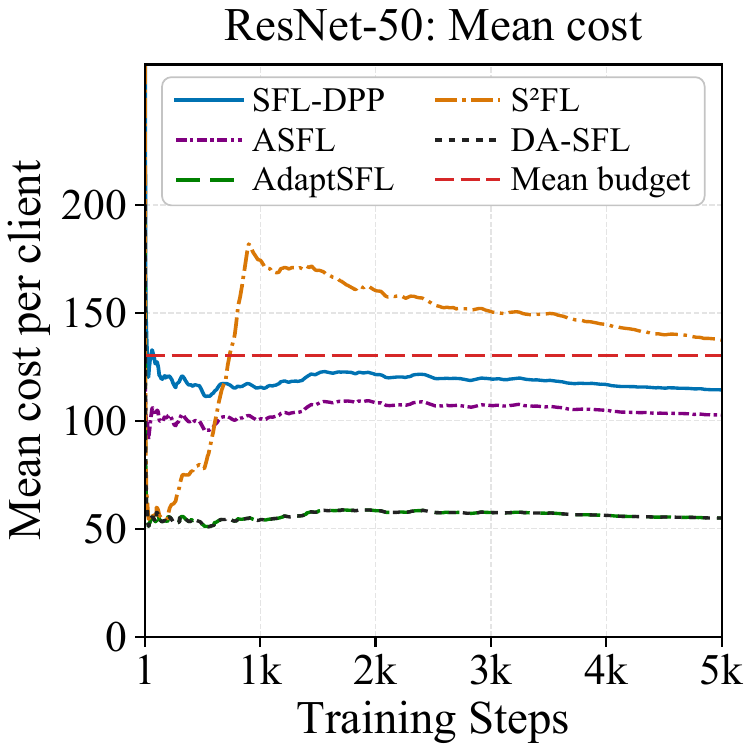}
        \caption{ResNet-50.}
        \label{fig:mean_resource_cost_resnet50}
    \end{subfigure}\hfill
    \begin{subfigure}[t]{0.48\linewidth}
        \centering
        \includegraphics[width=\linewidth]{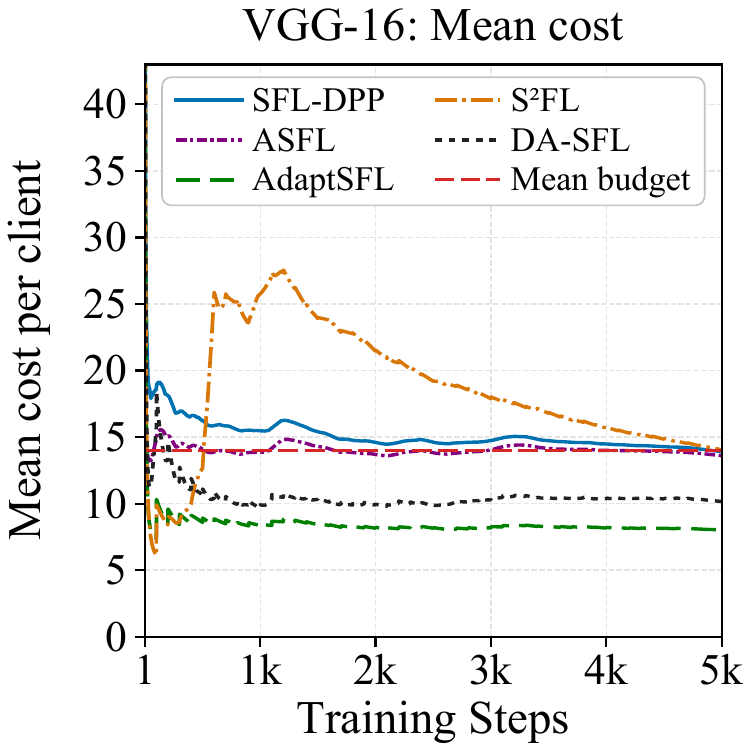}
        \caption{VGG-16.}
        \label{fig:mean_resource_cost_vgg16}
    \end{subfigure}
    \caption{Cumulative mean resource cost per client, averaged over five resource realizations. The red dashed line indicates the average client budget.}
    \label{fig:mean_resource_cost}
\end{figure}

\subsection{Experimental Setup}


We consider $N=10$ clients training ResNet-50~\cite{he2016deep} and VGG-16~\cite{simonyan2015very}
on both CIFAR-10 and CIFAR-100~\cite{krizhevsky2009learning}. We evaluate both i.i.d. and non-i.i.d. data distributions: in the i.i.d. setting, the training samples are uniformly partitioned across clients, whereas in the non-i.i.d. setting, the data are partitioned using a Dirichlet distribution with concentration parameter $\alpha=0.5$. Both architectures use group normalization.
For each model, we restrict cut-layer selection to block boundaries
so that each architectural block is executed entirely on the client or the server. Specifically, we set the candidate cut-layers to $\{4,10,13,22,25,31,40,43,49\}$ (after selected residual blocks) in ResNet-50, and to 
$\{1,2,4,7,10,13\}$ (after the first convolutional layer and each pooling layer) in VGG-16, where indices count main-path convolutional layers.
All methods use stochastic gradient descent with a log-cosine
learning-rate schedule. On both datasets, the learning rate decreases
from $0.005$ to $0.001$ for ResNet-50 and from $0.01$ to $0.002$
for VGG-16. Test accuracy is evaluated every $100$ training steps.
Within each model--dataset setting, all methods use the same data
partition, model initialization, and learning-rate schedule.

We set $\tau=0.01$ and use symmetric uplink and downlink costs,
$\lambda^{\mathrm{up}}_{i,t}=\lambda^{\mathrm{down}}_{i,t}=m_iZ_{i,t}$.
The client-specific parameters $m_i$, $\mu_i$, and $\Gamma_i$
remain fixed across steps and resource realizations and are shared
by all compared methods. 
We model channel-dependent communication costs as Markov processes
to capture their temporal correlation. Specifically, we consider
a simple two-state model for each client, where
$Z_{i,t}\in\{0.05,4.8\}$ evolves as an independent Markov chain.
Each chain is initialized from its stationary distribution, with
high-state probability $0.2$, giving $\mathbb{E}[Z_{i,t}]=1$.
Table~\ref{tab:experiment_parameters} summarizes the resource
evaluation settings. The reported intervals are the ranges of the
fixed client-specific parameters.

\begin{table}[t]
    \centering
    \caption{Resource evaluation parameters.}
    \label{tab:experiment_parameters}
    \footnotesize
    \setlength{\tabcolsep}{3pt}
    \renewcommand{\arraystretch}{1.17}
    \begin{tabular}{@{}
        >{\raggedright\arraybackslash}p{0.40\columnwidth}
        >{\centering\arraybackslash}p{0.25\columnwidth}
        >{\centering\arraybackslash}p{0.25\columnwidth}@{}}
        \toprule
        Parameter & ResNet-50 & VGG-16 \\
        \midrule
        Mini-batch size
            & $64$ & $64$ \\
        Aggregation interval $I$
            & $100$ & $100$ \\
        Control weight $V$
            & $1000$ & $2/3$ \\
        Computation weight $\tau$
            & $0.01$ & $0.01$ \\
        Cost scale $m_i$ 
            & \multicolumn{2}{c}{$[1500,4500]$} \\
        Computation coefficient $\mu_i$ 
            & $[2,8]$
            & $[18,56]$ \\
        Client budget $\Gamma_i$
            & $[67,220]$
            & $[3.5,30]$ \\
        Mean client budget
            & $130$ & $14$ \\
        Maximum search sweeps $K_{\mathrm{sw}}$
            & $3$ & $3$ \\
        \bottomrule
    \end{tabular}
\end{table}
To evaluate our framework, we compare the following five cut-layer selection schemes under the common resource model: 1) \emph{SFL-DPP} selects cut-layers using Algorithm~\ref{alg:controller}. 2) \emph{ASFL} selects a common cut-layer for all clients at each local training step following the scheme in~\cite{meng2026asfl}. 3) \emph{AdaptSFL} selects client-specific cut-layers following the scheme in~\cite{lin2025adaptsfl}. We fix the aggregation interval at $I=100$ and determine the cut-layers once before training using expected resource conditions. 4) \emph{S$^2$FL} selects client-specific cut-layers right after global aggregation using the median-based scheme in~\cite{yan2023s2fl}. 5) \emph{DA-SFL} adopts the cut-layer selection scheme in~\cite{xie2026dasfl}. At the start of each aggregation interval, each client selects the cut-layer with the lowest predicted interval cost based on current resource costs and retains it throughout that interval.

\subsection{Test Accuracy}
Figs.~\ref{fig:test_accuracy} and~\ref{fig:test_accuracy_iid} compare the test accuracy of the five schemes across all four model--dataset configurations under the non-i.i.d. and i.i.d. settings, respectively. In the comparisons shown, SFL-DPP achieves higher average test accuracy than the strongest baseline in both regimes. Under the non-i.i.d. setting in Fig.~\ref{fig:test_accuracy}, SFL-DPP improves average test accuracy over the final $10$ evaluations by $5.64$ and $1.53$ percentage points (pp) for ResNet-50 on CIFAR-10 and CIFAR-100, respectively, and by $1.18$ and $1.67$ pp for VGG-16. Moreover, across the entire training process, the average gains are $4.61$ and $2.32$ pp for ResNet-50, and $1.89$ and $3.02$ pp for VGG-16. Under the i.i.d. setting in Fig.~\ref{fig:test_accuracy_iid}, SFL-DPP maintains its advantage: over the final $10$ evaluations, it outperforms the strongest baseline by $1.53$ and $2.51$ pp for ResNet-50 on CIFAR-10 and CIFAR-100, and by $0.84$ and $1.10$ pp for VGG-16. Together, these results show that SFL-DPP provides consistent average accuracy gains across the model--dataset configurations and data distributions shown in the two figures.

Fig.~\ref{fig:mean_cut_layer} shows the mean cut-layer of different methods across training steps. It is found that SFL-DPP selects shallower
cut-layers on average than the compared baselines. At the end of
the resource evaluation, its cumulative mean cut-layer indices are
$11.18$ for ResNet-50 and $2.53$ for VGG-16, compared with baseline
ranges of $22.77$ to $43.00$ and $3.61$ to $10.60$, respectively.
These shallower cut-layers correspond to smaller client-side
submodels and more layers placed in the shared server-side model,
consistent with the controller's objective of limiting model
disagreement through parameter sharing.

Fig.~\ref{fig:mean_resource_cost} shows the cumulative mean resource
cost. At the end of the evaluation horizon, the cost averaged over
clients and five resource realizations reaches $87.8\%$ and $99.3\%$
of the average budget for ResNet-50 and VGG-16, respectively.
By adapting client-specific cut-layers at every local training step, SFL-DPP efficiently utilizes the available resource budget while enabling the accuracy gains.

\section{Conclusion}
\label{sec:conclusion}

In this paper, we studied online model splitting for split federated learning (SFL) over time-varying wireless networks under long-term client communication-computing budgets. We devised a weighted layer-migration protocol and a unified convergence analysis parameterized by layer-wise ages of disagreement. Guided by the resulting learning surrogate, we designed a causal Lyapunov drift-plus-penalty (DPP) controller that balances learning performance and resource usage, and also developed a low-complexity grouped greedy solver. We established performance guarantees for both methods, showing that they achieve sublinear convergence rates with vanishing constraint violation. Experimental results confirm that our framework significantly accelerates training and improves final test accuracy over state-of-the-art baselines. Future work includes deriving tighter convergence bounds and designing online splitting policies that incorporate stochastic training feedback.

\appendices
\section{Virtual-Center Preservation and Evolution}
\label{app:virtual}

For layer $\ell$ at step $t$, let $\bar\theta^-_{\ell,t}=\sum_i p_i\theta^-_{i,\ell,t}$ denote the data-weighted average of the pre-migration parameters. Because all transfers and merges operate on the same pre-migration snapshot, the migration rule~\eqref{eq:migration} gives
\begin{align}
\bar\theta_{\ell,t}=\sum_i p_i\theta_{i,\ell,t}
&=\sum_{i\in\mathcal C_{\ell,t}}p_i\theta^-_{i,\ell,t}
  +P_{\ell,t}\theta^s_{\ell,t}\nonumber\\
&=\sum_{i\in\mathcal C_{\ell,t}}p_i\theta^-_{i,\ell,t}
  +\sum_{i\in\mathcal S_{\ell,t}}p_i\theta^-_{i,\ell,t}
 =\bar\theta^-_{\ell,t}.
\label{eq:app_center_preservation}
\end{align}
The same identity holds trivially when $\mathcal S_{\ell,t}=\emptyset$, since $\mathcal C_{\ell,t}=\mathcal N$.

Next, by the parameter update~\eqref{eq:training_update} and the shared-gradient aggregation rule~\eqref{eq:gradients}, the post-training weighted average satisfies
\begin{align}
\sum_i p_i\widetilde\theta_{i,\ell,t}
&=\bar\theta_{\ell,t}
 -\eta\left(
 P_{\ell,t}g^s_{\ell,t}
 +\sum_{i\in\mathcal C_{\ell,t}}p_i g_{i,\ell,t}
 \right)\nonumber\\
&=\bar\theta_{\ell,t}-\eta\sum_i p_i g_{i,\ell,t},
\label{eq:app_center_update}
\end{align}
where the shared term vanishes when $P_{\ell,t}=0$. By~\eqref{eq:aggregation}, this weighted average is carried into step $t+1$ regardless of whether periodic aggregation occurs, i.e., $\bar\theta^-_{\ell,t+1}=\sum_i p_i\widetilde\theta_{i,\ell,t}$. Applying the migration invariance~\eqref{eq:app_center_preservation} at step $t+1$ then yields
\begin{equation}
\bar\theta_{\ell,t+1}
=\bar\theta_{\ell,t}-\eta\sum_i p_i g_{i,\ell,t},
\label{eq:app_virtual_recursion}
\end{equation}
which completes the proof of Lemma~\ref{lem:virtual_center}.

\section{Model Disagreement Bound}
\label{app:radius}

Throughout Appendices~\ref{app:radius} and~\ref{app:convergence}, we condition on the fixed resource parameters and exogenous cost trace, under which the cut-layer decisions, sharing groups, and ages are deterministic with respect to mini-batch randomness.
We prove Lemma~\ref{lem:disagreement_bound} by induction across migration, gradient updates, and periodic aggregation. At $t=0$, all layer copies coincide with the initial global model and all ages are zero, so~\eqref{eq:radius_bound} holds trivially. Suppose the pre-migration parameters satisfy $\mathbb E\|\theta^-_{i,\ell,t}-\bar\theta^-_{\ell,t}\|^2\leq4\eta^2G_\ell^2(a^-_{i,\ell,t})^2$ for all $i$ and $\ell$. Whenever $\mathcal S_{\ell,t}$ is nonempty, applying Jensen's inequality together with~\eqref{eq:migration}, \eqref{eq:app_center_preservation}, and the RMS rule~\eqref{eq:radius_migration} yields
\begin{align}
\mathbb E\|\theta^s_{\ell,t}-\bar\theta_{\ell,t}\|^2
&\leq\frac{1}{P_{\ell,t}}
 \sum_{i\in\mathcal S_{\ell,t}}p_i
 \mathbb E\|\theta^-_{i,\ell,t}-\bar\theta^-_{\ell,t}\|^2
 \nonumber\\
&\leq\frac{4\eta^2G_\ell^2}{P_{\ell,t}}
 \sum_{i\in\mathcal S_{\ell,t}}p_i(a^-_{i,\ell,t})^2
 =4\eta^2G_\ell^2(a^s_{\ell,t})^2.
\label{eq:app_radius_merge}
\end{align}
For any local copy $i\in\mathcal C_{\ell,t}$ (including a layer downloaded from the pre-migration shared copy), both the parameter and the disagreement age are inherited directly from the pre-migration snapshot, so~\eqref{eq:radius_bound} is preserved by migration as well.

For the gradient step, let $\bar g_{\ell,t}=\sum_i p_i g_{i,\ell,t}$ and let $\widehat g_{i,\ell,t}$ denote the gradient applied to client $i$'s layer-$\ell$ copy, namely $g^s_{\ell,t}$ for $i\in\mathcal S_{\ell,t}$ and $g_{i,\ell,t}$ for $i\in\mathcal C_{\ell,t}$. Using the norm $\|Y\|_{L^2}=(\mathbb E\|Y\|^2)^{1/2}$, Assumption~\ref{ass:second_moment} implies $\|g_{i,\ell,t}\|_{L^2}\leq G_\ell$, and Minkowski's inequality gives $\|g^s_{\ell,t}\|_{L^2}\leq G_\ell$ whenever $\mathcal S_{\ell,t}$ is nonempty. For $i\in\mathcal C_{\ell,t}$,
\[
\|g_{i,\ell,t}-\bar g_{\ell,t}\|_{L^2}
=\left\|\sum_{k\ne i}p_k(g_{i,\ell,t}-g_{k,\ell,t})\right\|_{L^2}
\leq 2G_\ell(1-p_i).
\]
Similarly, for $i\in\mathcal S_{\ell,t}$, the identity
\begin{equation}
g^s_{\ell,t}-\bar g_{\ell,t}
=\sum_{k\in\mathcal C_{\ell,t}}p_k(g^s_{\ell,t}-g_{k,\ell,t})
\end{equation}
yields $\|g^s_{\ell,t}-\bar g_{\ell,t}\|_{L^2}\leq 2G_\ell(1-P_{\ell,t})$. Combining both cases gives
\begin{equation}
\|\widehat g_{i,\ell,t}-\bar g_{\ell,t}\|_{L^2}
\leq 2G_\ell\delta_{i,\ell,t}.
\label{eq:app_gradient_gap}
\end{equation}

Let $\widetilde{\bar\theta}_{\ell,t}=\sum_i p_i\widetilde\theta_{i,\ell,t}$. Combining~\eqref{eq:training_update} with~\eqref{eq:app_center_update} and applying Minkowski's inequality, we obtain
\begin{align}
&\|\widetilde\theta_{i,\ell,t}
       -\widetilde{\bar\theta}_{\ell,t}\|_{L^2}\nonumber\\
&\quad\leq\|\theta_{i,\ell,t}-\bar\theta_{\ell,t}\|_{L^2}
 +\eta\|\widehat g_{i,\ell,t}-\bar g_{\ell,t}\|_{L^2}
 \nonumber\\
&\quad\leq2\eta G_\ell(a_{i,\ell,t}+\delta_{i,\ell,t}).
\label{eq:app_radius_step}
\end{align}
Squaring both sides shows that the induction hypothesis is preserved into step $t+1$ during non-aggregation steps by~\eqref{eq:radius_update} and~\eqref{eq:aggregation}. At an aggregation step, all layer copies are replaced by their common weighted average $\widetilde{\bar\theta}_{\ell,t}$ and all ages reset to zero, so the bound holds trivially as well. By~\eqref{eq:app_radius_merge}, the subsequent migration preserves~\eqref{eq:radius_bound}, which completes the induction and proves Lemma~\ref{lem:disagreement_bound}.

\section{Proof of Theorem~\ref{thm:convergence}}
\label{app:convergence}

Let $\mathbf g_t=(\sum_i p_i g_{i,\ell,t})_{\ell=1}^L$ and
$\mathbf m_t=\sum_i p_i\nabla F_i(\boldsymbol\theta_{i,t})$.
Conditioned on the pre-batch history $\mathcal H_t$,
Assumption~\ref{ass:gradient_noise} implies
\begin{align}
\mathbb E[\mathbf g_t\mid\mathcal H_t]&=\mathbf m_t,
\nonumber\\
\mathbb E[\|\mathbf g_t-\mathbf m_t\|^2\mid\mathcal H_t]
&\leq\left(\sum_i p_i^2\right)\sum_{\ell=1}^L\sigma_\ell^2,
\label{eq:app_noise_bound}
\end{align}
where the variance bound follows by decomposing the squared norm across layers and using the conditional uncorrelatedness of client gradient noises within each layer.

Applying $\beta$-smoothness to the virtual recursion~\eqref{eq:virtual}, substituting~\eqref{eq:app_noise_bound}, and using the identity $-\langle u,v\rangle=-(\|u\|^2+\|v\|^2-\|u-v\|^2)/2$, we obtain
\begin{align}
&\mathbb E[F(\bar{\boldsymbol\theta}_{t+1})\mid\mathcal H_t]
\leq F(\bar{\boldsymbol\theta}_t)
 -\frac{\eta}{2}\|\nabla F(\bar{\boldsymbol\theta}_t)\|^2
 \nonumber\\
&\quad +\frac{\eta}{2}\|\nabla F(\bar{\boldsymbol\theta}_t)-\mathbf m_t\|^2
 +\frac{\beta\eta^2}{2}
 \left(\sum_i p_i^2\right)\sum_{\ell=1}^L\sigma_\ell^2,
\label{eq:app_descent}
\end{align}
where the term $-\frac{\eta}{2}(1-\beta\eta)\|\mathbf m_t\|^2$ has been dropped since $\eta\leq1/\beta$.

To bound the gradient mismatch, Jensen's inequality and $\beta$-smoothness give
\begin{align}
\|\nabla F(\bar{\boldsymbol\theta}_t)-\mathbf m_t\|^2
&\leq\sum_i p_i
 \|\nabla F_i(\bar{\boldsymbol\theta}_t)
      -\nabla F_i(\boldsymbol\theta_{i,t})\|^2
 \nonumber\\
&\leq\beta^2\sum_{\ell=1}^L\sum_i p_i
 \|\bar\theta_{\ell,t}-\theta_{i,\ell,t}\|^2.
\end{align}
Taking expectation and applying~\eqref{eq:radius_bound} then yields
\begin{equation}
\mathbb E\|\nabla F(\bar{\boldsymbol\theta}_t)-\mathbf m_t\|^2
\leq4\beta^2\eta^2\Phi_t.
\label{eq:app_gradient_bias}
\end{equation}
Substituting~\eqref{eq:app_gradient_bias} into~\eqref{eq:app_descent}, taking total expectation, and summing over $t=0,\ldots,T-1$, we telescope the objective values and use $F(\bar{\boldsymbol\theta}_T)\geq F^\star$ from Assumption~\ref{ass:smoothness} to obtain
\begin{align}
\frac1T\sum_{t=0}^{T-1}
 \mathbb E\|\nabla F(\bar{\boldsymbol\theta}_t)\|^2
&\leq\mathsf{Base}_T
 +\frac{4\beta^2\eta^2}{T}\sum_{t=0}^{T-1}\Phi_t
\nonumber\\
&=\mathsf{Base}_T+\frac{4\beta^2\eta^2}{T}J_T,
\end{align}
where $\mathsf{Base}_T$ is defined in~\eqref{eq:base}. This proves~\eqref{eq:convergence}.

\section{Persistence-Weighted Decomposition}
\label{app:persistence}

By the RMS migration rule~\eqref{eq:radius_migration}, the data-weighted sum of squared disagreement ages is preserved for each layer:
\begin{equation}
\sum_i p_i a_{i,\ell,t}^2
=\sum_{i\in\mathcal C_{\ell,t}}p_i(a^-_{i,\ell,t})^2
  +P_{\ell,t}(a^s_{\ell,t})^2=\sum_i p_i(a^-_{i,\ell,t})^2.
\label{eq:app_proxy_preservation}
\end{equation}
The same identity holds trivially when $\mathcal S_{\ell,t}=\emptyset$.

In a non-aggregation step, \eqref{eq:radius_update} gives $a^-_{i,\ell,t+1}=a_{i,\ell,t}+\delta_{i,\ell,t}$. Expanding the squares and applying~\eqref{eq:app_proxy_preservation} at step $t+1$ yields
\begin{align}
\Phi_{t+1}&=\Phi_t+
\sum_{\ell=1}^L G_\ell^2\sum_i p_i
 \bigl(2a_{i,\ell,t}\delta_{i,\ell,t}+\delta_{i,\ell,t}^2\bigr)
 \nonumber\\
&=\Phi_t+\Psi_t,
\end{align}
where $\Psi_t=\Psi_t(\stateb_t,\cb_t)$ is defined in~\eqref{eq:potential_increment}. In an aggregation step, all ages reset to zero, so $\Phi_{t+1}=0$. Combining both cases gives~\eqref{eq:potential_recursion}.

Consider an aggregation interval starting at step $kI$. Because all ages reset at the end of the previous interval (or start at zero for $k=0$), \eqref{eq:app_proxy_preservation} gives $\Phi_{kI}=0$. Repeatedly applying the non-aggregation recursion yields
\begin{equation}
\Phi_{kI+r}=\sum_{j=0}^{r-1}\Psi_{kI+j},
\qquad 1\leq r\leq I-1.
\end{equation}
Exchanging the order of summation gives
\begin{align}
\sum_{r=0}^{I-1}\Phi_{kI+r}
&=\sum_{r=1}^{I-1}\sum_{j=0}^{r-1}\Psi_{kI+j}
\nonumber\\
&=\sum_{j=0}^{I-2}(I-1-j)\Psi_{kI+j}
 =\sum_{t=kI}^{(k+1)I-1}\rho_t,
\end{align}
where the last equality uses~\eqref{eq:penalty} and the fact that $w_{(k+1)I-1}=0$, so the final step of the interval contributes $\rho_{(k+1)I-1}=0$. Summing over all $T/I$ aggregation intervals proves~\eqref{eq:persistence}, completing the proof of Lemma~\ref{lem:persistence}.

\section{Proofs of the Performance Guarantees}
\label{app:performance}

Throughout this appendix, the disagreement and resource bounds hold deterministically on each exogenous uplink/downlink cost trace (with the client computation profile fixed); the stochastic-gradient assumptions are invoked only when transferring the disagreement bound to the learning iterates in Corollary~\ref{cor:transfer}. 

\subsection{Lyapunov Drift Bound}
\label{app:lyapunov}

From~\eqref{eq:queue}, \eqref{eq:queue_lyapunov}, and~\eqref{eq:performance_lyapunov}, applying $([x]^+)^2\leq x^2$ to each virtual queue and summing over $i\in\cN$ gives
\begin{align}
 \mathcal L_{t+1}-\mathcal L_t
 &\leq\tfrac12\sum_i\left[
      \bigl(Q_{i,t}+C_{i,t}-\Gamma_i\bigr)^2-Q_{i,t}^2\right]
      \nonumber\\
 &=\sum_i Q_{i,t}(C_{i,t}-\Gamma_i)
      +\tfrac12\sum_i(C_{i,t}-\Gamma_i)^2,
 \label{eq:drift}
\end{align}
which proves~\eqref{eq:performance_queue_drift}. Since $0\leq C_{i,t}(\cb)\leq C_{i,\max,t}$ and $0\leq\Gamma_i\leq C_{i,\max,t}$ for every $\cb\in\cA$ (Section~\ref{sec:lyapunov_control}), we have $|C_{i,t}-\Gamma_i|\leq C_{i,\max,t}$ and hence
\[
 \frac12\sum_i(C_{i,t}-\Gamma_i)^2
 \leq\frac12\sum_i C_{i,\max,t}^2.
\]
Adding $V\rho_t$ yields~\eqref{eq:performance_dpp_bound}, whose action-dependent terms form the DPP objective $\mathcal D_t$ in~\eqref{eq:dpp_objective}--\eqref{eq:dpp}. Under Assumption~\ref{ass:budget}, the same derivation holds with the uniform upper bounds $C_{i,\max}$.

\subsection{Disagreement Bound and Convergence}

Both the exact DPP rule~\eqref{eq:dpp} (by minimization) and Algorithm~\ref{alg:controller} (by initializing at $\cb_t^{\mathrm{mr}}$ and accepting only strict decreases in $\mathcal D_t$) satisfy~\eqref{eq:reference_dominance}. Since $C_{i,t}\geq C_{i,t}^{\mathrm{mr}}$ and $Q_{i,t}\geq0$ for every client, rearranging~\eqref{eq:reference_dominance} yields~\eqref{eq:penalty_dominance}.

We next derive the phase envelope $\overline{\rho}_j$ for $I\geq2$. Recall $\chi=\sum_i p_i(1-p_i)$, $\zeta=\sum_i p_i(1-p_i)^2$, and $\delta_{\max}=1-\min_i p_i$. We claim by induction that at phase $j_t=j\in\{0,\ldots,I-1\}$, every pre- and post-migration age is at most $j\delta_{\max}$ under any admissible cut-layer choice. This holds at $j=0$ because aggregation resets all ages to zero. Migration either copies a pre-migration age or takes a weighted root-mean-square, neither of which can exceed the maximum pre-migration age; moreover, each training step increments a local age by $1-p_i\leq\delta_{\max}$ and a nonempty shared age by $1-P_{\ell,t}\leq\delta_{\max}$ (since $P_{\ell,t}\geq\min_i p_i$), advancing the bound from $j\delta_{\max}$ to $(j+1)\delta_{\max}$ until the next reset.

For any candidate cut-layer vector and layer $\ell$, let $P=P_{\ell,t}$ and define
\begin{align*}
 e_\ell&=\sum_i p_i\delta_{i,\ell,t}
        =P(1-P)+\sum_{i\in\cC_{\ell,t}}p_i(1-p_i),\\
 d_\ell&=\sum_i p_i\delta_{i,\ell,t}^2
        =P(1-P)^2+\sum_{i\in\cC_{\ell,t}}p_i(1-p_i)^2,
\end{align*}
where the shared term vanishes when $P=0$. Since $P\geq p_i$ for every $i\in\cS_{\ell,t}$, we have
\begin{align}
 \chi-e_\ell
 &=P^2-\sum_{i\in\cS_{\ell,t}}p_i^2\geq0,\nonumber\\
 \zeta-d_\ell
 &=\sum_{i\in\cS_{\ell,t}}p_i
       \bigl((1-p_i)^2-(1-P)^2\bigr)\geq0.
 \label{eq:group_bounds}
\end{align}
Combining~\eqref{eq:group_bounds} with the age bound $a_{i,\ell,t}\leq j_t\delta_{\max}$ gives
\begin{align*}
 \sum_i p_i\bigl(2a_{i,\ell,t}\delta_{i,\ell,t}
                    +\delta_{i,\ell,t}^2\bigr)
 &\leq 2j_t\delta_{\max}e_\ell+d_\ell\\
 &\leq 2j_t\delta_{\max}\chi+\zeta.
\end{align*}
In particular, layer $1$ is always local with $a_{i,1,t}=j_t(1-p_i)$ and $\delta_{i,1,t}=1-p_i$, contributing exactly $(2j_t+1)G_1^2\zeta$ to $\Psi_t$, whereas layers above $\bar L$ have $P=1$ and zero increment. Summing over all layers and multiplying by $w_t=I-1-j_t$ yields, for $I\geq2$ and $j\in\{0,\ldots,I-1\}$,
\begin{align}
 \overline{\rho}_j
 =(I-1-j)\Bigl[&(2j+1)G_1^2\zeta\nonumber\\
   &+(2j\delta_{\max}\chi+\zeta)\sum_{\ell=2}^{\bar L}G_\ell^2\Bigr],
 \label{eq:phase_penalty_bound}
\end{align}
with $\overline{\rho}_{I-1}=0$. Consequently, every admissible candidate $\cb\in\cA$ (and in particular $\cb_t^{\mathrm{mr}}$) satisfies
\begin{equation}
 0\leq \rho_t(\stateb_t,\cb)\leq\overline{\rho}_{j_t}.
 \label{eq:phase_envelope}
\end{equation}

Writing $w_j=I-1-j$, the elementary sums over an aggregation interval are
\begin{align}
 \sum_{j=0}^{I-1}w_j&=\frac{I(I-1)}{2},\nonumber\\
 \sum_{j=0}^{I-1}jw_j&=\frac{I(I-1)(I-2)}{6},\nonumber\\
 \sum_{j=0}^{I-1}(2j+1)w_j&=\frac{I(I-1)(2I-1)}{6}.
 \label{eq:phase_weight_sums}
\end{align}
Averaging~\eqref{eq:phase_penalty_bound} over $j=0,\ldots,I-1$ using~\eqref{eq:phase_weight_sums} yields $\frac1I\sum_{j=0}^{I-1}\overline{\rho}_j=\mathsf A_I$, with $\mathsf A_I$ defined in~\eqref{eq:average_disagreement_bound}. When $T$ is a multiple of $I$, summing~\eqref{eq:penalty_dominance} over $t=0,\ldots,T-1$ and applying~Lemma~\ref{lem:persistence}, \eqref{eq:queue_correction}, and~\eqref{eq:phase_envelope} gives
\[
 J_T+q_T
 \leq\sum_{t=0}^{T-1}\rho_t^{\mathrm{mr}}
 \leq\frac{T}{I}\sum_{j=0}^{I-1}\overline{\rho}_j
 =T\mathsf A_I.
\]
Since $J_T\geq0$ and $q_T\geq0$, it follows that $0\leq q_T\leq T\mathsf A_I$, proving Theorem~\ref{thm:guarantee}.

Under the additional assumptions of Theorem~\ref{thm:convergence}, substituting $J_T/T\leq\mathsf A_I-q_T/T$ into~\eqref{eq:convergence} immediately yields~\eqref{eq:transfer}, which proves Corollary~\ref{cor:transfer}. Setting $\eta_T=\gamma/\sqrt T$ then gives
\[
 \mathsf{Base}_T
 =\frac{2(F(\bar{\thb}_0)-F^\star)}{\gamma\sqrt T}
  +\frac{\beta\gamma}{\sqrt T}
   \left(\sum_i p_i^2\right)\sum_{\ell=1}^L\sigma_\ell^2,
\]
while the disagreement term becomes $\frac{4\beta^2\gamma^2}{T}(\mathsf A_I-q_T/T)\leq\frac{4\beta^2\gamma^2\mathsf A_I}{T}$. For fixed $I$, client weights, and learning constants, this yields~\eqref{eq:convergence_order} in Remark~\ref{rem:learning_resource_scaling}.

\subsection{Per-Client Resource Bounds}

Under Assumption~\ref{ass:budget}, $C_{i,t}^{\mathrm{mr}}\leq\Gamma_i-\sigma_i$ for every client $i$, and~\eqref{eq:phase_envelope} implies $\rho_t^{\mathrm{mr}}\leq \rho_{\max}$ with $\rho_{\max}$ defined in~\eqref{eq:penalty_ceiling}. Combining the uniform drift bound from Appendix~\ref{app:lyapunov} with~\eqref{eq:reference_dominance} gives
\begin{align*}
 \Delta_t+V\rho_t
 &\leq\frac12\sum_i C_{i,\max}^2
       +\sum_i Q_{i,t}(C_{i,t}^{\mathrm{mr}}-\Gamma_i)
       +V\rho_t^{\mathrm{mr}}\\
 &\leq\frac12\sum_i C_{i,\max}^2
       -\sum_i\sigma_i Q_{i,t}+V\rho_{\max},
\end{align*}
which proves~\eqref{eq:performance_reference_drift}.

We now bound each virtual queue using a threshold argument
similar to that in~\cite[Lemma~4]{yu2017dynamic}. To bound each queue individually, we use the fact that $C_{i,t}\geq C_{i,t}^{\mathrm{mr}}$ for every $i\in\cN$. From~\eqref{eq:reference_dominance} and $\rho_t\geq0$,
\begin{equation}
 0\leq\sum_i Q_{i,t}(C_{i,t}-C_{i,t}^{\mathrm{mr}})
 \leq V(\rho_t^{\mathrm{mr}}-\rho_t)\leq V\rho_{\max}.
 \label{eq:component_cost_gaps}
\end{equation}
Because every summand on the left-hand side is nonnegative, each individual client satisfies $Q_{i,t}(C_{i,t}-C_{i,t}^{\mathrm{mr}})\leq V\rho_{\max}$. Combining this with $C_{i,t}^{\mathrm{mr}}\leq\Gamma_i-\sigma_i$ yields
\begin{equation}
 Q_{i,t}(C_{i,t}-\Gamma_i)
 \leq-\sigma_i Q_{i,t}+V\rho_{\max}.
 \label{eq:queue_negative_drift}
\end{equation}
Hence, if $Q_{i,t}>V\rho_{\max}/\sigma_i$, then $C_{i,t}<\Gamma_i$ and queue $i$ decreases; otherwise $Q_{i,t}\leq V\rho_{\max}/\sigma_i$, and its next value is at most $V\rho_{\max}/\sigma_i+(C_{i,\max}-\Gamma_i)^+=d_i+V\rho_{\max}/\sigma_i$. Starting from $Q_{i,0}=0$, induction proves~\eqref{eq:individual_queue_bound}.

Next, fix any client $i\in\cN$ and let $x_{i,t}=C_{i,t}-\Gamma_i$ and $r_{i,t}=C_{i,t}-C_{i,t}^{\mathrm{mr}}$. Since $C_{i,t}^{\mathrm{mr}}\leq\Gamma_i$ and $C_{i,t}\geq C_{i,t}^{\mathrm{mr}}$, we have $r_{i,t}\geq[x_{i,t}]^+\geq0$ and $[x_{i,t}]^+\leq d_i$. Consider the nondecreasing potential $\mathcal W_i(z)=\tfrac12[(z-d_i)^+]^2$ for $z\geq0$. If $x_{i,t}\leq0$, then $Q_{i,t+1}\leq Q_{i,t}$ and thus
\[
 \mathcal W_i(Q_{i,t+1})-\mathcal W_i(Q_{i,t})
 \leq0\leq Q_{i,t}r_{i,t}.
\]
If $0<x_{i,t}\leq d_i$, then $Q_{i,t+1}=Q_{i,t}+x_{i,t}$ and
\begin{align}
 \mathcal W_i(Q_{i,t+1})-\mathcal W_i(Q_{i,t})
 &=\int_0^{x_{i,t}}[Q_{i,t}+u-d_i]^+\,du\nonumber\\
 &\leq Q_{i,t}x_{i,t}\leq Q_{i,t}r_{i,t},
 \label{eq:shifted_queue_increment}
\end{align}
where the first inequality uses $u\leq x_{i,t}\leq d_i$ and $Q_{i,t}\geq0$. Summing over $t=0,\ldots,T-1$ and using the nonnegativity of every client's term $Q_{k,t}r_{k,t}$ gives
\begin{equation}
 \frac12[(Q_{i,T}-d_i)^+]^2
 \leq\sum_{t=0}^{T-1}Q_{i,t}r_{i,t}\leq Vq_T,
 \label{eq:shifted_queue_sum}
\end{equation}
so $Q_{i,T}\leq d_i+\sqrt{2Vq_T}$ for every integer $T\geq1$.

Finally, the queue recursion~\eqref{eq:queue} implies $Q_{i,t+1}\geq Q_{i,t}+C_{i,t}-\Gamma_i$; summing from $0$ to $T-1$ and taking positive parts yields $\nu_{i,T}\leq Q_{i,T}/T$, completing the proof of Theorem~\ref{thm:resource_budgets}. Combining~\eqref{eq:individual_queue_bound} and~\eqref{eq:correction_queue_bound} gives~\eqref{eq:budget_guarantee} for all $T\geq1$, and combining with Theorem~\ref{thm:guarantee} gives~\eqref{eq:joint_learning_resource} when $T$ is a multiple of $I$. Since all constants above are independent of $V$ and $T$ for fixed $I$, choosing $V=vT^a$ ($0\leq a<1$) for a given horizon $T$ yields $\nu_{i,T}=O(T^{a-1})$. If in addition $q_T=\Theta(T^b)$ with $0\leq b\leq1$, then~\eqref{eq:budget_guarantee} yields
\[
 \nu_{i,T}
=O\!\left(T^{\min\{a,(a+b)/2\}-1}\right),
\]
establishing~\eqref{eq:conditional_budget_order}, while the learning correction $4\beta^2\gamma^2 q_T/T^2$ scales as $\Theta(T^{b-2})$, as stated in Remark~\ref{rem:learning_resource_scaling}.
\section{Cached Evaluation and Complexity of the Grouped Solver}
\label{app:complexity}

This appendix derives the per-step search complexity of Algorithm~\ref{alg:controller}. Within a given step $t$, all candidate evaluations are performed with the observed state $\stateb_t$ (including incoming ages, preceding cuts, and uplink/downlink costs) and virtual queues $\mathbf Q_t$ held fixed; we suppress $t$ in local notation where convenient. For each layer $\ell\leq\bar L$, let $u_{i,\ell}=a^-_{i,\ell,t}$ denote client $i$'s incoming disagreement age.

For a candidate server set $S\subseteq\cN$ at layer $\ell$, we cache the four summary statistics
\begin{align*}
 P&=\sum_{i\in S}p_i,&
 Z&=\sum_{i\in S}p_i u_{i,\ell}^2,\\
 R&=\sum_{i\notin S}p_i u_{i,\ell}(1-p_i),&
 D&=\sum_{i\notin S}p_i(1-p_i)^2.
\end{align*}
By~\eqref{eq:radius_update}, \eqref{eq:radius_migration}, and~\eqref{eq:potential_increment}, layer $\ell$'s contribution to $\Psi_t$ is
\begin{equation}
 \psi_\ell(S)=G_\ell^2
 \left[2(1-P)\sqrt{PZ}+2R+P(1-P)^2+D\right].
 \label{eq:cached_layer_penalty}
\end{equation}
For $P>0$, the shared disagreement age is $\sqrt{Z/P}$ and its cross term simplifies to $2P(1-P)\sqrt{Z/P}=2(1-P)\sqrt{PZ}$; for $P=0$, the shared terms in~\eqref{eq:cached_layer_penalty} vanish identically. Adding or removing a single client updates these four cached sums, and hence $\psi_\ell(S)$, in $O(1)$ time.

Similarly, client $i$'s resource cost for a candidate cut $k\in\cK$ is
\(h_i(k)=\lambda^{\mathrm{up}}_{i,t}B^{\mathrm{up}}_{i,t}(k)
        +\lambda^{\mathrm{down}}_{i,t}B^{\mathrm{down}}_{i,t}(k)
        +\tau\mu_i H_k,
\)
where the directional volumes are given by~\eqref{eq:directional_volumes}. Because the communication and workload profiles are precomputed, evaluating $h_i(k)$ takes $O(1)$ time in both the $j_t=0$ and $j_t>0$ cases.

At layer $\ell$, a group $B$ contains clients whose current cuts lie in $\{\ell-1,\ell\}$. Switching one member $i\in B$ between these two cuts changes only its resource cost and the sharing configuration of layer $\ell$. Let $\cb$ and $\cb'$ differ by this switch, and let $S$ and $S'$ be their server sets at layer $\ell$. Then
\begin{equation}
 \begin{aligned}
 \mathcal D_t(\cb')-\mathcal D_t(\cb)
 ={}&Q_{i,t}\bigl[h_i(c'_i)-h_i(c_i)\bigr]\\
 &+Vw_t\bigl[\psi_\ell(S')-\psi_\ell(S)\bigr].
 \end{aligned}
 \label{eq:group_switch}
\end{equation}
Thus, the cached sums and precomputed profiles give the exact change in the full DPP objective~\eqref{eq:dpp_objective} in $O(1)$ time.

For a group $B$ of size $m=|B|$, enumerating its $2^m$ assignments in Gray-code order starting from the current assignment changes one client per step, allowing~\eqref{eq:group_switch} to update the objective in $O(1)$ time without rescanning the group or other layers. Tracking the index of the first minimizing assignment and applying it only if it strictly reduces the objective restores the updated cuts and caches in $O(m)$ time while deterministically breaking ties. Including group setup, evaluating a group of size $m$ requires $O(m+2^m)$ time.

Constructing the minimum-resource action, initial layer caches, and initial objective takes $O(N\bar L)$ time. At each layer $\ell\in\{2,\ldots,\bar L\}$, scanning the clients takes $O(N)$ time and forms at most $\lceil N/b\rceil$ consecutive groups of size at most $b$; this scan cost is absorbed by $O(\lceil N/b\rceil(b+2^b))$ since $b\lceil N/b\rceil\geq N$. Across at most $K_{\mathrm{sw}}$ sweeps, the total per-step complexity is therefore
$ O\!\left(N\bar L+
 K_{\mathrm{sw}}\bar L\left\lceil\frac Nb\right\rceil(b+2^b)\right)$.

For $N\geq2$, choosing $b=\lceil\log_2N\rceil$ satisfies $b=\Theta(\log_2N)$, $2^b=O(N)$, and $b\leq N$, yielding an overall complexity of $O(K_{\mathrm{sw}}\bar L N^2/\log_2N)$.

Finally, maintaining four cached sums per layer and processing one group at a time requires $O(\bar L+b)$ auxiliary memory beyond the input state, precomputed profiles, and current cut vector. Strict objective descent prevents cycling, and the sweep cap $K_{\mathrm{sw}}$ guarantees the stated complexity even if the search does not terminate early.
\bibliographystyle{IEEEtran}
\bibliography{reference}
\end{document}